\documentclass[a4paper,11pt]{article}
\usepackage{iftex}
\ifPDFTeX\pdfoutput=1\fi
\ifXeTeX\PassOptionsToPackage{xetex}{hyperref}\fi
\usepackage{jheppub}
\usepackage{amsmath,amssymb}
\usepackage{graphicx}
\usepackage{booktabs}
\usepackage{placeins}
\usepackage{xcolor}
\usepackage[breakable]{tcolorbox}

\usepackage{orcidlink}

\newif\ifauthornotes \authornotestrue
\newtcolorbox{authornotebox}{breakable, colback=blue!4, colframe=blue!55!black,
  boxrule=0.5pt, arc=1pt, left=4pt, right=4pt, top=3pt, bottom=3pt, fontupper=\small}

\newcommand{\dd}{\mathrm{d}}
\newcommand{\ii}{\mathrm{i}}
\newcommand{\Real}{\operatorname{Re}}
\newcommand{\Imag}{\operatorname{Im}}

\newcommand{\nferm}{n_{\mathrm{ferm}}}
\newcommand{\nmom}{n_{\mathrm{mom}}}
\newcommand{\Dferm}{D_{\mathrm{ferm}}}
\newcommand{\Dmom}{D_{\mathrm{mom}}}
\newcommand{\nexact}{n_{\mathrm{exact}}}
\newcommand{\Dexact}{D_{\mathrm{exact}}}
\newcommand{\thetatherm}{\theta_{\mathrm{therm}}}
\newcommand{\thetaprod}{\theta_{\mathrm{prod}}}
\newcommand{\Neff}{N_{\mathrm{eff}}}

\title{Temperature reweighting of complex Langevin trajectories in the one-site Hubbard model}

\author[a]{Anosh Joseph~\orcidlink{0000-0003-4288-8207},}
\author[b,c]{Arpith Kumar~\orcidlink{0000-0002-5887-3803},}
\author[a]{and Akash Singh~\orcidlink{0009-0008-2011-3017}}

\affiliation[a]{National Institute for Theoretical and Computational Sciences, \\
School of Physics, and Mandelstam Institute for Theoretical Physics, \\
University of the Witwatersrand, \\
Johannesburg, Wits 2050, South Africa}
\affiliation[b]{Fakult\"at f\"ur Physik, Universit\"at Bielefeld, \\
D-33615 Bielefeld, Germany}
\affiliation[c]{Key Laboratory of Quark and Lepton Physics (MOE) and Institute of Particle Physics, \\
Central China Normal University, Wuhan 430079, China}
\emailAdd{anosh.joseph@wits.ac.za}
\emailAdd{arpith.kumar@uni-bielefeld.de}
\emailAdd{akash.singh@wits.ac.za}

\abstract{We test whether temperature reweighting improves complex Langevin estimates of density and double occupancy in the one-site repulsive Hubbard model by comparing both observables with their exact thermal values. As the temperature decreases, direct complex Langevin estimates show larger discrepancies. Double occupancy can deviate substantially at chemical potentials where the density remains close to its exact value. We use the measured drift distributions to select $\beta_0 U = 0.5$ as the reference and check both observables against their exact values at this temperature. Reweighting to $\beta U=5$ and $10$ reproduces the chemical-potential dependence of both observables.
At $\beta U=10$, it recovers the density plateaus missed by direct complex Langevin. At $\beta U = 15$, the uncertainties grow near the occupation steps.
At $\beta U=20$, reweighting still improves the density on the singly occupied plateau, but phase cancellations near the steps can make the reweighted estimates unreliable.}


\begin{document}
\maketitle

\section{Introduction} 
\label{sec:intro} 

Conventional Monte Carlo importance sampling requires a real, nonnegative weight. 
When the weight changes sign or is complex, large contributions can nearly cancel, making the remaining signal difficult to resolve. 
This sign problem arises in fermionic many-body systems and in QCD at nonzero baryon chemical potential \cite{Loh:1990zz, deForcrand:2009zkb, Nagata:2021ugx}. 
The computational complexity of the generic fermionic sign problem \cite{Troyer:2004ge} motivates methods adapted to particular systems \cite{Gattringer:2016kco, Berger:2019odf, Aarts:2026uiu}. 

Complex Langevin (CL) dynamics extends stochastic quantization to systems with complex weights \cite{Parisi:1980ys, Damgaard:1987rr, Parisi:1983mgm, Klauder:1983sp}. 
The fields evolve in complex space with a drift obtained from the action. 
CL has been applied to the relativistic Bose gas at finite density \cite{Aarts:2008wh}, to QCD at nonzero density \cite{Sexty:2013ica, Aarts:2014bwa}, to supersymmetric models \cite{Joseph:2019sof, Joseph:2020gdh}, and to quantum many-body systems \cite{Berger:2019odf}. 
Even when the stochastic process reaches a stationary distribution, its averages can differ from those on the original integration contour. 
The integrations by parts used to justify CL require sufficient decay of the distribution at infinity and near drift poles \cite{Aarts:2009uq, Aarts:2011ax, Scherzer:2018hid, Scherzer:2019lrh, Seiler:2020mkh}. 
Large field excursions and visits near zeros of the fermion determinant can lead to incorrect averages \cite{Aarts:2017vrv, Mollgaard:2013qra, Nishimura:2015pba}. 
Practical diagnostics include the decay of the drift distribution \cite{Nagata:2016vkn, Nagata:2018net}, estimates of boundary terms \cite{Scherzer:2018hid, Scherzer:2019lrh}, Schwinger--Dyson relations \cite{Aarts:2011ax, Salcedo:2018fvt, Mandl:2025mav}, and thermodynamic consistency checks based on the configurational temperature \cite{Joseph:2025fcd, Joseph:2025xbn, JosephKumarLattice2025}. 
The limitations of these tests are discussed in ref. \cite{Mandl:2026ebc}. 

The one-site repulsive Hubbard model
\cite{Hubbard1963, Gutzwiller1963, Kanamori1963} brings these issues
into a setting where the results can be checked directly. 
Its auxiliary-field integral has a complex weight, and the four
occupation states give exact thermal expectation values. 
Tanizaki, Hidaka and Hayata showed that interference among multiple complex saddles is needed to reproduce the density steps as the temperature approaches zero \cite{Tanizaki:2015rda}. 
This saddle structure also helps explain the failure of direct CL in this model \cite{Hayata:2015lzj, TanizakiLattice2016}. 
The same integral has been studied using optimized contours \cite{PasztorPesznyak2026}. 
Mandl found that tuning the imaginary noise at $\beta U = 30$ and
$\mu = 0$ can recover the exact density while discrepancies persist
in higher field moments \cite{Mandl:2026ebc}. 
We therefore follow both density and double occupancy, which probe different properties of the sampled fields. 

When direct CL estimates are inaccurate at the desired parameters, one can try reweighting the trajectories generated at a reference point where the exact benchmarks are reproduced more closely. 
Reweighting between parameter values is standard in Monte Carlo calculations \cite{Ferrenberg:1988yz, Ferrenberg:1989ui}. 
Berges and Sexty used it in stochastic simulations of real-time dynamics \cite{Berges:2007nr}, and Hayata, Hidaka, and Tanizaki used it to restore the relative saddle phases in the one-site Hubbard model \cite{Hayata:2015lzj}, which requires prior knowledge of the saddles. 
Bloch formulated reweighting from an auxiliary CL ensemble in chemical potential and tested it in a one-dimensional integral and in two-dimensional strong-coupling QCD \cite{Bloch:2017ods, Bloch:2017sfg}. 
The method has also been tested in the Stephanov random-matrix model \cite{BlochGlesaaen2018}. 

In this paper, we reweight in temperature at fixed chemical potential, which has not been explored in CL. We use the one-site repulsive Hubbard model to investigate whether temperature reweighting can improve CL estimates at low temperatures.  
The availability of exact thermal averages allows us to assess the accuracy of both direct and reweighted CL for two observables: density and double occupancy. 
For each observable, we consider two analytically equivalent estimators that differ in their dependence on the auxiliary field. 

We summarize our main results below. 
\begin{enumerate} 
\item The accuracy of direct CL depends on the observable considered. 
At $\beta U = 2$, the density remains close to the exact curve over much of the chemical-potential range, whereas double occupancy already shows substantial discrepancies. 
At $\mu/U = - 0.1$, for example, the density differs from the exact value by less than $2 \%$, while both estimates of double occupancy have the wrong sign. 
The measured drift distributions also decay more slowly than at $\beta U = 0.5$. 
The density alone can, therefore, give a misleading impression of the accuracy of CL (sections \ref{sec:diagnostics} and \ref{sec:directresults}). 

\item The two estimators of a given observable can differ considerably in their statistical precision. 
At $\beta U = 0.5$, the fermionic and moment estimates of the density have comparable uncertainties. 
For double occupancy, however, the fermionic estimates generally lie closer to the exact curve and have smaller statistical uncertainties, despite the presence of poles in the fermionic estimator. 
A high-temperature expansion suggests that this difference arises from the weaker sensitivity of the fermionic estimator to fluctuations in the real part of the auxiliary field (section \ref{sec:referenceensemble}). 

\item We select $\beta_0 U = 0.5$ as the reference temperature from the measured drift distributions and check it against the exact benchmarks for both observables.
At $\beta U=5$ and $10$, the reweighted estimates of both observables follow the exact thermal curves over the range of chemical potentials studied.
At $\beta U=10$, the reweighted density resolves the occupation plateaus missed by direct CL.
At $\beta U = 15$, the uncertainties grow near the occupation steps.
At $\beta U = 20$ and $\mu/U = 0.2$ and $0.8$, reweighting reduces the absolute deviation of the density from about $0.27$ to less than $0.016$ for both estimators. Near the occupation steps at this temperature, phase cancellations make the mean reweighting factor difficult to determine.
At $\mu/U=-0.1$, both density estimates deviate substantially from the exact value despite their small quoted uncertainties.
At the fixed target $\beta U = 15$, reweighting from $\beta_0 U = 0.5$ generally gives smaller statistical uncertainties than reweighting from $\beta_0 U = 0.4$ (sections \ref{sec:rwresults} and \ref{sec:rwcomparison}). 
\end{enumerate} 

The paper is organized as follows. 
Section \ref{sec:model} introduces the model, its exact solution, the estimators, and the complex saddles. 
Section \ref{sec:cl} compares direct CL with the exact solution and describes the choice of the reference ensemble. 
Section \ref{sec:rw} develops temperature reweighting and presents the results. 
Section \ref{sec:discussion} summarizes and discusses the prospects for larger systems. 
Appendix \ref{app:deriv} treats half-filling and the error analysis, and Appendix \ref {app:supplement} collects supplementary figures and numerical checks. 

\section{The one-site Hubbard model} 
\label{sec:model} 

The repulsive Hubbard model \cite{Hubbard1963, Gutzwiller1963, Kanamori1963} describes the competition between hopping, which delocalizes the fermions, and the energy cost of double occupation.
For nearest-neighbor hopping with amplitude $t$ and on-site repulsion $U>0$, the grand-canonical Hamiltonian is
\begin{equation}
H_{\mathrm{lat}} =
-t\sum_{\langle i,j\rangle,\sigma}
\bigl(c_{i\sigma}^{\dagger}c_{j\sigma}
+c_{j\sigma}^{\dagger}c_{i\sigma}\bigr)
+U\sum_i n_{i\uparrow}n_{i\downarrow}
-\mu\sum_{i,\sigma}n_{i\sigma}.
\label{eq:Hlat}
\end{equation}
Each nearest-neighbor pair $\langle i,j\rangle$ occurs once.
The operators $c_{i\sigma}^{\dagger}$ and $c_{i\sigma}$ create and annihilate a fermion of spin $\sigma=\uparrow,\downarrow$ at site $i$, and $n_{i\sigma}=c_{i\sigma}^{\dagger}c_{i\sigma}$.

In the atomic limit, $t=0$, the sites decouple.
A single site then suffices to compute the density and double occupancy exactly.
The auxiliary-field integral for this site still has a fluctuating complex phase, so we can test CL and temperature reweighting against the exact solution.

\subsection{Hamiltonian and exact thermodynamics} 

Setting $t=0$ and suppressing the site index in eq.~\eqref{eq:Hlat}, we obtain for one site
\begin{equation}
H=U n_\uparrow n_\downarrow-\mu n,\qquad
n=n_\uparrow+n_\downarrow,\qquad
n_\sigma=c_\sigma^\dagger c_\sigma,\qquad U>0.
\label{eq:H}
\end{equation}
Since $H$ depends only on the commuting number operators, it is diagonal in the occupation basis $|n_\uparrow,n_\downarrow\rangle$.
The total occupation operator
$n=n_\uparrow+n_\downarrow$ has eigenvalues
$n=0,1,2$.
The four basis states and their energies are
\begin{center} 
\begin{tabular}{lccc} 
\toprule 
State & $n$ & $n_\uparrow n_\downarrow$ & Energy \\ 
\midrule 
$|0,0\rangle$ (empty) & 0 & 0 & 0 \\
$|1,0\rangle$ (spin up) & 1 & 0 & $-\mu$ \\
$|0,1\rangle$ (spin down) & 1 & 0 & $-\mu$ \\
$|1,1\rangle$ (doubly occupied) & 2 & 1 & $U-2\mu$ \\
\bottomrule 
\end{tabular} 
\end{center} 

Setting $k_B=1$ and $\beta=1/T$, we evaluate the grand-canonical trace in this basis and obtain
\begin{equation}
Z=\operatorname{Tr}e^{-\beta H}
=1+2e^{\beta\mu}+e^{\beta(2\mu-U)}.
\label{eq:Zexact} 
\end{equation} 
The density $\langle n\rangle$ and double occupancy $D=\langle n_\uparrow n_\downarrow\rangle$ follow from the thermodynamic derivatives
\begin{equation} 
\langle n \rangle = \frac{1}{\beta} 
\left. \frac{\partial \ln Z}{\partial \mu} \right|_{\beta, U}, 
\qquad 
D = - \frac{1}{\beta} 
\left. \frac{\partial \ln Z}{\partial U}\right|_{\beta, \mu}. 
\label{eq:thermoderiv} 
\end{equation}

Using eq. \eqref{eq:Zexact} we have 
\begin{equation} 
\langle n \rangle = \frac{2 e^{\beta \mu} + 2 e^{\beta (2 \mu - U)}}{Z}, \qquad 
D = \frac{e^{\beta (2 \mu - U)}}{Z}. 
\label{eq:exact} 
\end{equation} 
As $T\to0$, the density approaches $0$, $1$ and $2$ for $\mu<0$, $0<\mu<U$ and $\mu>U$, respectively.
Double occupancy has only one step, from $0$ for $\mu<U$ to $1$ for $\mu>U$.
At each transition, three states are degenerate.
Their equal thermal weights give $(\langle n\rangle,D)\to(2/3,0)$ at $\mu=0$ and $(4/3,1/3)$ at $\mu=U$.
Finite temperature smooths the steps in both observables.
Under the particle--hole transformation,
\begin{equation}
n_\sigma\mapsto 1-n_\sigma,\qquad
n\mapsto 2-n,\qquad
H(\mu)\mapsto H(U-\mu)+U-2\mu.
\label{eq:phmap}
\end{equation}

The additive constant cancels from normalized averages, giving 
\begin{equation} 
\langle n \rangle(\mu) = 2 - \langle n \rangle(U - \mu), 
\qquad 
D (U - \mu) = 1 - \langle n \rangle(\mu) + D(\mu). 
\label{eq:phobs} 
\end{equation} 
At $\mu=U/2$, the transformation leaves the Hamiltonian invariant.
Equation~\eqref{eq:phobs} then gives $\langle n\rangle=1$ at every temperature, corresponding to half filling.

\subsection{Auxiliary-field representation} 

To formulate CL for this model, we express the discrete thermal trace as an integral over a continuous field.
We first write the interaction in terms of the total occupation so that a single Gaussian integral suffices to decouple the two spin states.
Using $n_\sigma^2=n_\sigma$ and $[n_\uparrow,n_\downarrow]=0$, we have
\begin{equation}
n^2=n+2n_\uparrow n_\downarrow,\qquad
H=\frac{U}{2}n^2-\left(\mu+\frac{U}{2}\right)n.
\label{eq:n2}
\end{equation}

In the sector with occupation $n$, the Hubbard--Stratonovich identity \cite{Stratonovich1957, Hubbard:1959ub} replaces the quadratic term in the exponent by a linear coupling to a real field $x$,
\begin{equation}
e^{- \beta U n^2 / 2} = \sqrt{\frac{\beta}{2 \pi U}}
\int_{- \infty}^{\infty} \dd x \, e^{- \beta x^2 / (2 U)} e^{\ii \beta x n}.
\label{eq:HS}
\end{equation}

Substituting this relation into the thermal trace gives one factor, 
$1 + e^{\beta (\ii x + \mu + U / 2)}$, per spin. 
The partition function and the effective action are 
\begin{equation} 
\begin{aligned} 
Z &= \operatorname{Tr} e^{- \beta H} = \sqrt{\frac{\beta}{2 \pi U}} 
\int_{- \infty}^{\infty} \dd x \, e^{- S_\beta(x)}, \\ 
S_\beta(x) &= \frac{\beta x^2}{2 U} - 2 \ln\bigl[1 + e^{\beta v(x)}\bigr], 
\end{aligned} 
\label{eq:S} 
\end{equation} 
where 
\begin{equation} 
v(x) = \ii x + \mu + \frac{U}{2}. 
\label{eq:v} 
\end{equation} 

Tanizaki, Hidaka, and Hayata obtained the same representation by reducing the imaginary-time path integral to the zero mode of the 
auxiliary field \cite{Tanizaki:2015rda}. 
The field $x$, the interaction $U$, and the chemical potential $\mu$ have the units of energy. 
We set $U = 1$ in the simulations and report results in terms of $\beta U$ and $\mu / U$. 
The weight 
\begin{equation} 
e^{- S_\beta(x)} = e^{- \beta x^2 / (2 U)} \bigl[1 + e^{\beta v(x)}\bigr]^2 
\label{eq:integrand} 
\end{equation} 
is generally complex even for real $x$, including at half filling. 
The phase fluctuates along the real integration contour, whereas every term in the occupation sum~\eqref{eq:Zexact} is positive.
The sign problem in this calculation thus arises from the auxiliary-field representation.

\subsection{Two estimators for each observable} 
\label{sec:estimators} 

The auxiliary-field representation allows us to express the density and double occupancy in two different ways. 
We first obtain the estimators directly from the fermionic contribution to the partition function. 
For the density, differentiating $\bigl[1 + e^{\beta v(x)}\bigr]^2$ with respect to $\mu$ gives $2 \beta e^{\beta v(x)}\bigl[1 + e^{\beta v(x)}\bigr]$. 

For double occupancy, we expand the same factor as $1 + 2 e^{\beta v(x)} + e^{2 \beta v(x)}$. 
The three Gaussian integrals give $1$, $2 e^{\beta \mu}$, and $e^{\beta(2 \mu - U)}$, respectively. 
Only the last term depends on $U$, so 
\begin{equation}
- \frac{1}{\beta} \frac{\partial Z}{\partial U} = e^{\beta (2 \mu - U)} 
= \sqrt{\frac{\beta}{2 \pi U}} \int_{- \infty}^{\infty} \dd x \, e^{- \beta x^2 / (2 U)} e^{2 \beta v(x)}. 
\label{eq:doublederivative}
\end{equation}

Using the thermodynamic relations in eq. \eqref{eq:thermoderiv} and writing both observables as normalized averages with the weight in eq. \eqref{eq:integrand}, we obtain the fermionic estimators 
\begin{equation} 
n_{\mathrm{ferm}}(x; \beta) = \frac{2}{1 + e^{- \beta v(x)}}, 
\qquad 
D_{\mathrm{ferm}}(x; \beta) = \frac{1}{\bigl[1 + e^{- \beta v(x)}\bigr]^2}. 
\label{eq:fermobs} 
\end{equation} 

Alternatively, both observables can be expressed in
terms of the moments of the auxiliary field. For a fixed occupation $n=0,1,2$, we define
the normalized auxiliary-field average by
\begin{equation}
\langle f(x)\rangle_n =
\frac{\displaystyle\int_{-\infty}^{\infty}\dd x\,
f(x)e^{-\beta x^2/(2U)+\ii\beta xn}}
{\displaystyle\int_{-\infty}^{\infty}\dd x\,
e^{-\beta x^2/(2U)+\ii\beta xn}}.
\label{eq:sectoraverage}
\end{equation}

Completing the square in the exponent gives
\begin{equation}
-\frac{\beta x^2}{2U}+\ii\beta xn
=-\frac{\beta}{2U}(x-\ii Un)^2
-\frac{\beta U n^2}{2}.
\label{eq:completesquare}
\end{equation}
The first and second moments of the
auxiliary field at fixed occupation are therefore
\begin{equation}
\langle x\rangle_n=\ii Un,\qquad
\langle x^2\rangle_n=\frac{U}{\beta}-U^2n^2.
\label{eq:fieldmoments}
\end{equation}
Averaging eq.~\eqref{eq:fieldmoments}
over the occupation sectors with their thermal
weights and using eq.~\eqref{eq:n2}, we obtain
the moment estimators
\begin{equation}
n_{\mathrm{mom}}(x)=-\frac{\ii x}{U},
\qquad
D_{\mathrm{mom}}(x;\beta)
=\frac{U/\beta-x^2}{2U^2}+\frac{\ii x}{2U}.
\label{eq:sd}
\end{equation}

The density relation
$\langle n\rangle=-\ii\langle x\rangle/U$
also follows from the auxiliary-field equation
of motion \cite{Tanizaki:2015rda}.
The different temperature dependence of the
moment estimators follows directly from
eq.~\eqref{eq:fieldmoments}. At fixed occupation, the first moment
is independent of $\beta$, whereas the second
moment contains the Gaussian variance $U/\beta$.
Consequently, the temperature dependence of
$\nmom$ enters entirely through the distribution
of the auxiliary field, while $\Dmom$ also
depends explicitly on $\beta$.

The two estimators of each observable give identical thermal averages on the original integration contour. 
Their analytic structures, however, differ. 
The fermionic estimators have simple and double poles for the density and double occupancy, respectively, at the zeros of the fermion determinant. 
The moment estimators are polynomials in the auxiliary field and remain finite at these zeros. 
The absence of poles does not necessarily imply smaller statistical uncertainties. 
In particular, the estimation of double occupancy through eq. \eqref{eq:sd} requires an accurate determination of the second field moment. 
We evaluate both representations on the same CL trajectories. 
Their comparison provides an internal consistency check that can be performed even in the absence of an exact solution. 
In the present model, the availability of the exact thermal averages further allows us to examine how the choice of estimator affects the accuracy and statistical precision of both direct and reweighted CL estimates. 

\subsection{Complex saddles and the origin of the occupation steps} 
\label{sec:complexfield} 

We continue the auxiliary field to $z = x + \ii y$. 
The original contour is the real axis. 
From eqs. \eqref{eq:v} and \eqref{eq:integrand}, the weight is entire in $z$. 
Under $z \mapsto - \bar z$, the weight and both pairs of estimators go into their complex conjugates. 
Their averages on the original contour are therefore real. 
Under the particle--hole transformation, the weight satisfies 
\begin{equation} 
e^{- S_\beta(2 \ii U - z; \mu)} = e^{\beta(2 \mu - U)} e^{- S_\beta(z; U - \mu)}; 
\label{eq:phweight} 
\end{equation} 
shifting the image contour $\Imag z = 2U$ back to the real axis gives $Z(\mu) = e^{\beta(2 \mu - U)} Z(U - \mu)$, consistent with eq. \eqref{eq:phobs}. 

\paragraph{Zeros and poles.} 
The fermion factor $1 + e^{\beta v(z)}$ vanishes at 
\begin{equation} 
z_\ell = \frac{(2\ell + 1) \pi}{\beta} + \ii \left(\mu + \frac{U}{2}\right), \qquad \ell \in \mathbb Z. 
\label{eq:poles} 
\end{equation} 
These points are double zeros of the weight and simple poles of the CL drift. 
We refer to the line $\Imag z = \mu + U / 2$ as the pole line. 
Its height is independent of temperature, while the separation between neighboring poles is $2 \pi / \beta$. 
The zeros of the weight cancel the poles of the fermionic estimators in the original integrands. 
The moment estimators are polynomials in $z$. 

\paragraph{Saddles.} 

To understand the origin of the occupation steps in the auxiliary-field representation, we examine the saddle points of the action and their relative contributions to the partition function. 
The saddle-point equation $S_\beta'(z) = 0$ gives 
\begin{equation} 
e^{\beta v(z)} = \frac{z}{2 \ii U - z}. 
\label{eq:saddle} 
\end{equation} 
Taking the logarithm on both sides, we obtain 
\begin{equation} 
\beta \left(\ii z_m + \mu + \frac{U}{2}\right) = \ln\left(\frac{z_m}{2 \ii U - z_m}\right) + 2 \pi \ii m, \qquad m \in \mathbb Z, 
\label{eq:saddlelog} 
\end{equation} 
where $\ln$ denotes the principal logarithm and $m$ labels the different branches of the logarithm. 
For large $\beta U$ and fixed $m$, the leading solution in the interval $-U/2 < \mu < 3 U/2$ is $z_m \simeq \ii (\mu + U/2)$. 
Substituting this expression into the logarithm on the right-hand side of eq. \eqref{eq:saddlelog} gives, away from the endpoints of the interval \cite{Tanizaki:2015rda, Hayata:2015lzj}, 
\begin{equation} 
z_m \simeq \ii \left(\mu + \frac{U}{2}\right) + \frac{1}{\beta} \left(
2 \pi m + \ii \ln\frac{3 U/2 - \mu}{\mu + U/2} \right). 
\label{eq:tower} 
\end{equation} 
To this order, the saddles are separated by $2 \pi / \beta$ along the real direction, with the real part of each saddle lying midway between two neighboring determinant zeros in eq. \eqref{eq:poles}. 
Retaining only the $m = 0$ saddle gives the mean-field density in the zero-temperature limit, $\langle n \rangle \simeq - \ii z_0 / U \to \mu / U + 1/2$, which misses the occupation steps of the exact solution \cite{Tanizaki:2015rda, TanizakiLattice2016}. 

To examine the contributions of the remaining saddles, we substitute eq. \eqref{eq:tower} into the action \eqref{eq:S}. 
Writing $S_m = S_\beta(z_m)$, we obtain \cite{Tanizaki:2015rda, Hayata:2015lzj} 
\begin{equation} 
\Real(S_m - S_0) \simeq \frac{2 \pi^2 m^2}{\beta U}, 
\qquad \Imag S_m \simeq 2 \pi m \left(\frac{\mu}{U} + \frac12\right). \label{eq:saddleactions} 
\end{equation} 
The real part of the action difference determines the exponential suppression of each saddle relative to $z_0$, while the imaginary part determines its phase. 
As the temperature decreases, the suppression of the subleading saddles becomes weaker. 
In particular, the saddles satisfying $\Real(S_m - S_0) \lesssim 1$ lie in the range $|m| \lesssim \sqrt{\beta U / 2} / \pi$, so their number grows as $\sqrt{\beta U}$. 

To examine the role of the relative phases, we combine the contributions of the saddles $z_m$ and $z_{-m}$. 
Keeping only the exponential saddle weights in eq.~\eqref{eq:saddleactions} and omitting fluctuation prefactors gives the semiclassical sum \cite{Tanizaki:2015rda}
\begin{equation} 
Z_{\mathrm{sc}} \simeq e^{- S_0} \left[1 + 2 \sum_{m = 1}^{\infty} e^{- 2 \pi^2 m^2 / (\beta U)} \cos\left(2 \pi m \left(\frac{\mu}{U} + \frac12\right)\right)\right]. 
\label{eq:saddlesum} 
\end{equation} 
At half filling, $\mu = U/2$, all the cosine factors are unity and the saddle contributions add constructively. 
At $\mu = 0$ and $\mu = U$, where the ground-state occupation changes, the cosine factors reduce to $(-1)^m$, giving an alternating sum. 
The relative phases therefore introduce a chemical-potential dependence in the saddle sum that contributes to the density through $\langle n \rangle = \beta^{-1} \partial_\mu \ln Z$. 
Neglecting these phases leaves only the mean-field contribution to the density at this order. 
Tanizaki, Hidaka, and Hayata showed that interference among the complex saddles is essential for recovering the occupation steps at low temperature \cite{Tanizaki:2015rda, TanizakiLattice2016}. 
The loss of these relative phases has also been proposed as a semiclassical explanation for the incorrect convergence of CL in this model \cite{Hayata:2015lzj}. 

Since eq. \eqref{eq:tower} is obtained in the large-$\beta U$ limit, we solve the saddle-point equation \eqref{eq:saddle} numerically to determine the relative saddle weights at the temperatures considered in this work. 
Table \ref{tab:saddles} gives the action difference $\Real(S_{\pm1} - S_0)$ and the corresponding exponential suppression factor at $\mu / U = 0.2$. 
We also compare the numerical results with the asymptotic expression in eq. \eqref{eq:saddleactions}. 

\begin{table}[ht] 
\centering 
\begin{tabular}{cccc} 
\toprule 
$\beta U$ & $\Real(S_{\pm1} - S_0)$ & $e^{-\Real(S_{\pm1} - S_0)}$ & $2\pi^2/(\beta U)$ \\ 
\midrule
0.5 & 15.63 & $1.6\times10^{-7}$ & 39.48 \\
1    & 9.40  & $8.3\times10^{-5}$ & 19.74 \\
2    & 5.72  & $3.3\times10^{-3}$ & 9.87  \\
10   & 1.64  & $0.19$             & 1.97  \\
15   & 1.16  & $0.32$             & 1.32  \\
20   & 0.89  & $0.41$             & 0.99  \\ 
\bottomrule 
\end{tabular} 
\caption{Real part of the action difference between the first subleading saddles $z_{\pm1}$ and the leading saddle $z_0$, and the corresponding exponential suppression factor at $\mu / U = 0.2$. 
The saddle points are obtained by solving eq. \eqref{eq:saddle} numerically. 
Over the interval $-0.25 \leq \mu / U \leq 1.25$, the action differences vary by less than $0.2$. 
The last column gives the asymptotic estimate from eq. \eqref{eq:saddleactions}.} 
\label{tab:saddles} 
\end{table} 

At $\beta U = 0.5$, the first subleading saddles are suppressed relative to the leading saddle by a factor of $1.6 \times 10^{-7}$, compared with $0.19$ at $\beta U = 10$ and $0.32$ at $\beta U = 15$. 
The asymptotic expression overestimates the action difference at higher temperatures and approaches the numerical results as $\beta U$ increases. 
The strong suppression of the subleading saddles at high temperature motivates our choice of a high-temperature reference ensemble for 
temperature reweighting. 
We discuss the choice of reference temperature in section~\ref{sec:referenceensemble}.

\section{Direct complex Langevin} 
\label{sec:cl} 

In direct CL, we generate the trajectories at the temperature at which we evaluate the observables.
We first examine where the complexified auxiliary field $z$ is sampled relative to the poles of the drift, the deterministic part of the Langevin evolution.
We use the measured distributions of the drift magnitude to select a reference temperature for reweighting.
We then check the density and double occupancy at this temperature against their exact thermal values.

\subsection{Dynamics and implementation} 
\label{sec:implementation} 

We evolve the complexified auxiliary field $z = x + \ii y$ with real Gaussian noise 
\begin{equation} 
\frac{\dd z}{\dd\theta} = K_\beta(z) + \eta(\theta), \qquad 
\langle \eta(\theta) \eta(\theta') \rangle = 2 \delta(\theta - \theta'), 
\label{eq:langevin} 
\end{equation} 
where $\theta$ is the Langevin time. 
The drift follows from the action in eq. \eqref{eq:S} 
\begin{equation} 
K_\beta(z) = - S_\beta'(z) = - \frac{\beta z}{U} + \frac{2 \ii \beta}{1 + e^{- \beta v(z)}}. 
\label{eq:drift} 
\end{equation} 
We display the dependence of $S_\beta$ and $K_\beta$ on $\beta$ explicitly because we vary the temperature at fixed $U$ and $\mu$ in each reweighting calculation.
The first term in eq.~\eqref{eq:drift} points towards the origin.
The fermionic term $\ii \beta \nferm(z; \beta)$ has simple poles at the determinant zeros in eq. \eqref{eq:poles}. 
Near each zero $z_\ell$, $K_\beta(z) \simeq 2 / (z - z_\ell)$. 
We use the Euler--Maruyama discretization 
\begin{equation} 
z_{n+1} = z_n + \epsilon_n K_\beta(z_n) + \sqrt{2 \epsilon_n} \, \eta_n, \qquad 
\eta_n \sim \mathcal N(0, 1), 
\label{eq:euler} 
\end{equation} 
with the adaptive step size \cite{Aarts:2009dg, AartsJamesLattice2010} 
\begin{equation} 
\epsilon_n = \bar\epsilon\min\left(1, \frac{\bar K}{|K_\beta(z_n)|}\right), 
\label{eq:adaptive} 
\end{equation} 
and $\epsilon_n = \bar\epsilon$ at a drift zero. 
This restricts the deterministic displacement per update to $\epsilon_n |K_\beta(z_n)| \leq \bar\epsilon \bar K$. 
We initialize $\bar K$ with the mean drift magnitude over the initial configurations and update it as a running mean over chains and thermalization updates. 
We keep $\bar K$ fixed during production. 

We perform direct simulations at $\beta U=0.5$, $2$, $10$, and $20$, from the high-temperature regime to low temperatures, where the occupation steps are well developed.
At each temperature we use eleven chemical potentials, $\mu/U=-1,-0.7,\ldots,2$, spanning both steps.
We generate separate reference trajectories at $\beta_0 U=0.5$ and, for the comparison in section~\ref{sec:rwcomparison}, at $\beta_0 U=0.4$. 

For each parameter point in the direct scan and in both reference ensembles, we use 100 chains and a step-size cap $\bar\epsilon=5\times10^{-5}$.
Each chain starts at $\Imag z = 0$, with $\Real z$ drawn from a Gaussian distribution of zero mean and width $\sqrt{U / \beta}$. 
We discard the first $2 \times 10^ {6}$ updates to allow thermalization and perform $ 10^ {7} $ production updates per chain. 
Recording a measurement every 100 updates gives $10^5$ measurements per chain and $10^7$ per ensemble. 
At $\beta_0 U = 0.5$, the mean Langevin times per chain for thermalization and production are $\thetatherm \approx 85$ and $\thetaprod \approx 423$, respectively, in units $U = 1$. 
Appendix~\ref{app:settings} shows a representative Langevin history and compares fixed and adaptive step sizes at the main reference temperature.
We evaluate the estimators in eqs. \eqref{eq:fermobs} and \eqref{eq:sd} at the saved pre-update fields. 
Since the step size is adaptive, we weight each measurement by the corresponding Langevin step \cite{AartsJamesLattice2010}, 
\begin{equation} 
\widehat O_{\mathrm{CL}} = \frac{\sum_n \epsilon_n O(z_n)}{\sum_n \epsilon_n}. 
\label{eq:average} 
\end{equation} 
We compare the real parts of the estimates with the exact results through the signed residuals 
\begin{equation} 
\Delta n = \Real\widehat n - \nexact, \qquad 
\Delta D = \Real\widehat D - \Dexact. 
\label{eq:residuals} 
\end{equation} 
Statistical uncertainties are estimated using a delete-one-chain jackknife, with each independent chain forming one bin. 
For a ratio, we omit the same chain from the numerator and denominator. 
For a paired difference, we omit the same chain from both estimates (appendix \ref{app:stat}). 
Unless otherwise stated, error bars represent one standard error. 

\subsection{Properties of the Langevin dynamics} 
\label{sec:diagnostics} 

\begin{figure}[htbp] 
\centering 
\includegraphics[width=\textwidth]{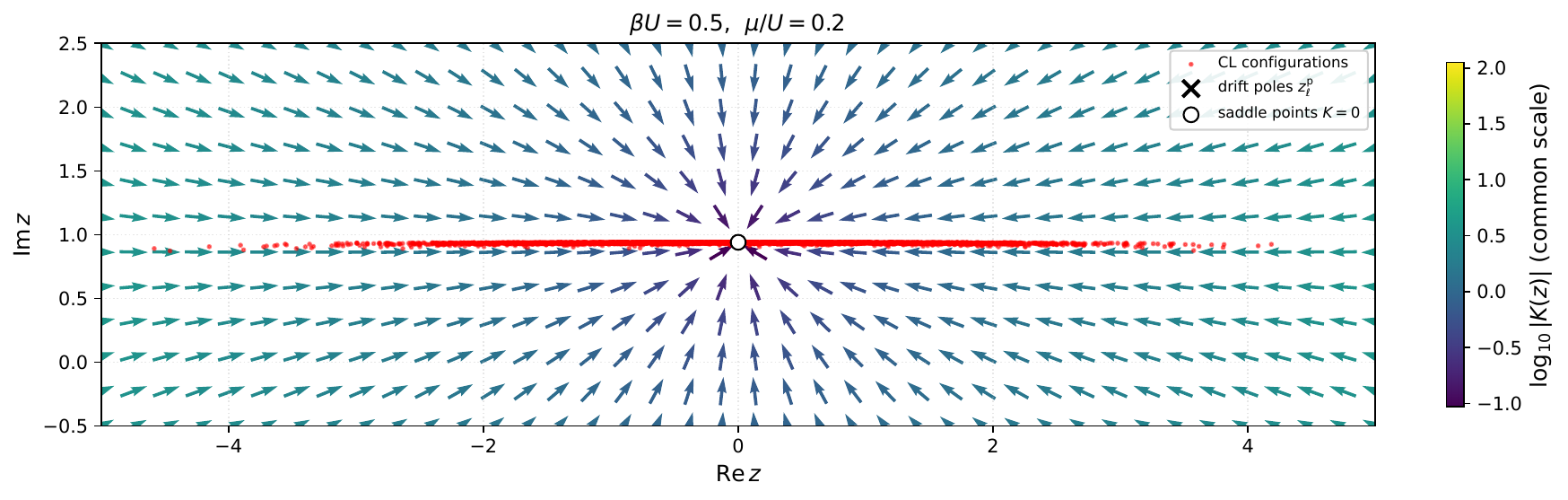} \\[1ex] 
\includegraphics[width=\textwidth]{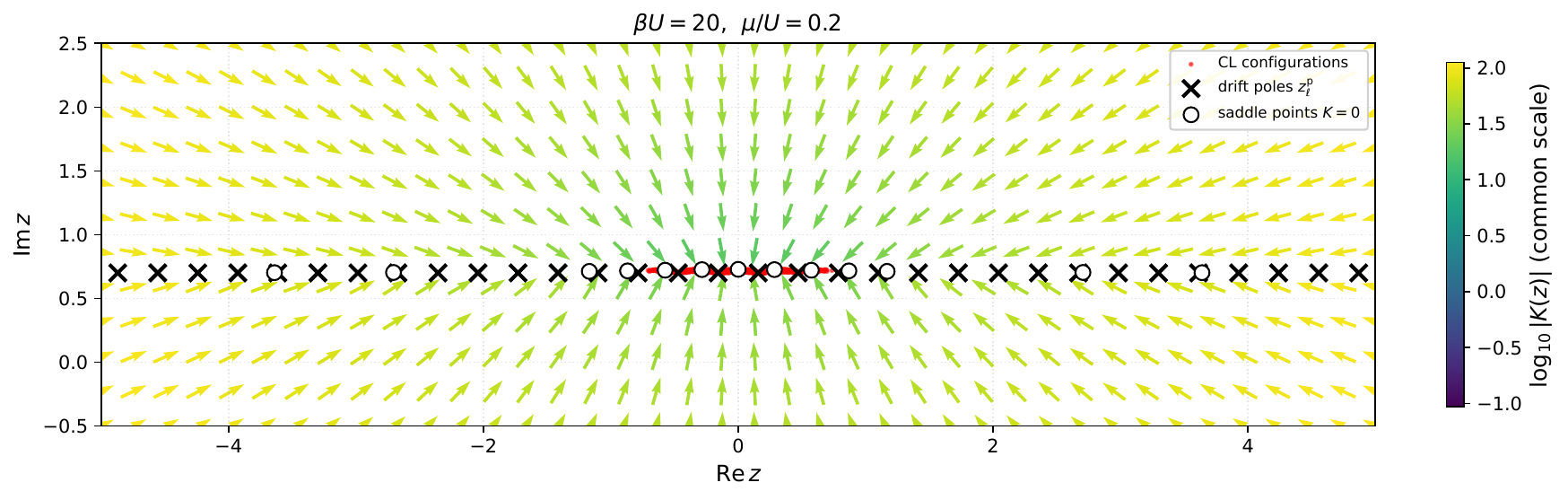} 
\caption{Distribution of the complexified auxiliary field at $\mu / U = 0.2$ for $\beta U = 0.5$ (upper) and $\beta U = 20$ (lower). 
Red dots represent sampled configurations, crosses mark the drift poles, and circles mark the saddle points. 
Arrows indicate the direction of the drift and colors give $\log_{10}|K_\beta(z)|$ on a common scale.} 
\label{fig:geometry} 
\end{figure}

At $\mu/U=0.2$, figure~\ref{fig:geometry} compares the distribution of $z$ in the complex plane at the highest and lowest temperatures of the direct scan considered here, $\beta U=0.5$ and $20$.
We also show the drift field, its poles and its zeros. 
The poles are the determinant zeros in eq. \eqref{eq:poles}, while the zeros of the drift are the saddle points of the action. 

At this chemical potential, the poles lie on the line $\Imag z=\mu+U/2=0.7\,U$ at both temperatures.
At $\beta U=0.5$ the sampled fields form a narrow band around the leading saddle at $\Imag z\simeq0.94\,U$.
The nearest poles, at $\Real z=\pm2\pi U$, lie outside the upper panel.
At $\beta U=20$, the spacing $2\pi/\beta$ between neighboring poles is smaller by a factor of 40.
The fields now concentrate close to the pole line and extend over several intervals between poles. This change in the distribution of the field is consistent with the saddle hierarchy in table \ref{tab:saddles}. 
At $\mu / U = 0.2$, the relative exponential weight $e^{- \Real(S_{\pm1} - S_0)}$ increases from $1.6 \times10^{-7}$ at $\beta U = 0.5$ to $0.19$ at $\beta U = 10$
and $0.41$ at $\beta U = 20$. 

\paragraph{Drift distributions.} 

Large drift magnitudes can arise from excursions of the complexified field or from configurations close to the determinant zeros, where $|K_\beta(z)| \simeq 2 / |z - z_\ell|$. 
Insufficient localization of the probability distribution and singularities of the drift can invalidate the integrations by parts used in the justification of CL \cite{Aarts:2013uza, Mollgaard:2013qra, Nishimura:2015pba, Aarts:2017vrv}. 
The drift criterion requires the probability distribution of the drift magnitude to fall off at least exponentially \cite{Nagata:2016vkn, Nagata:2018net}. 

\begin{figure}[htbp] 
\centering 
\includegraphics[width=\textwidth]{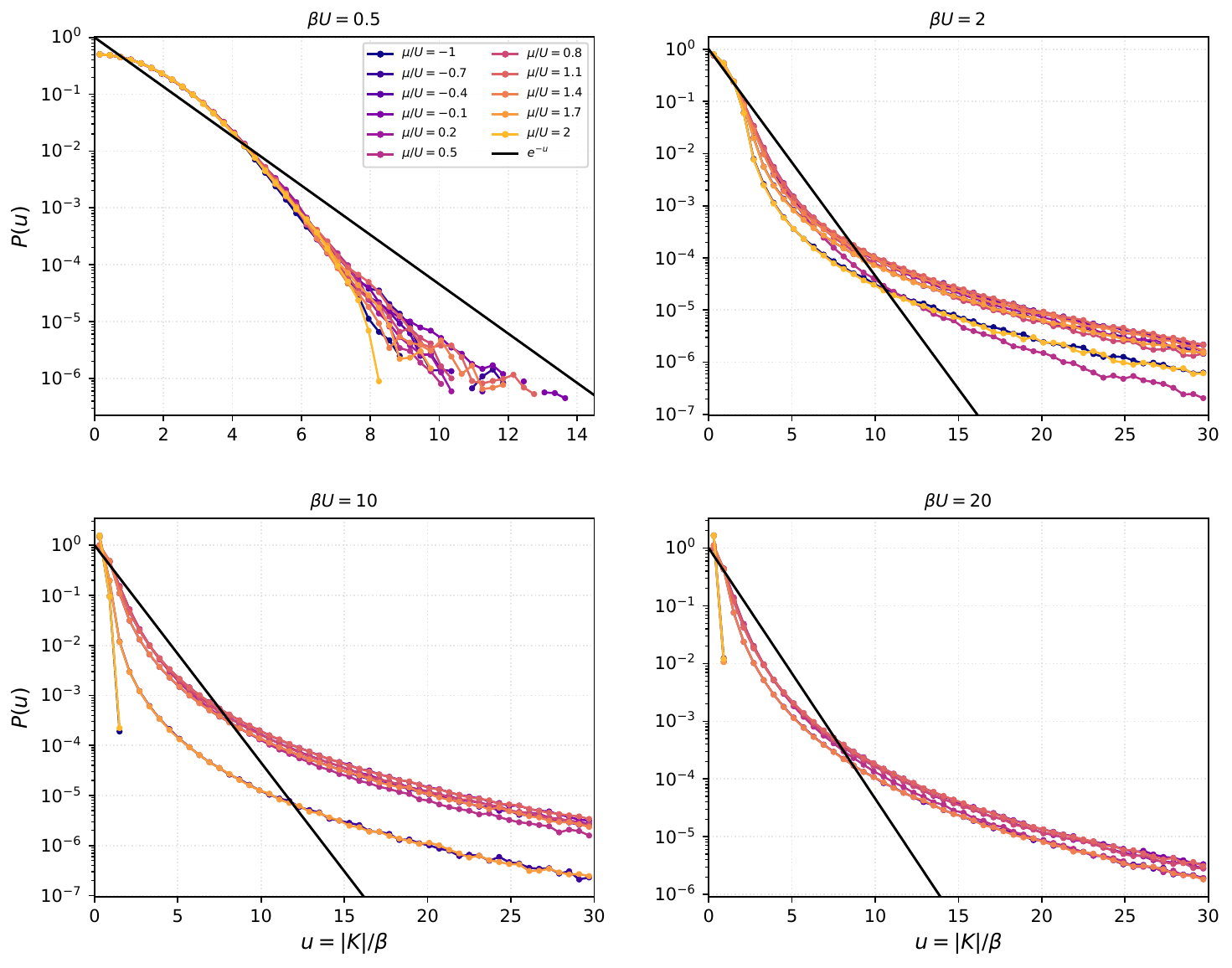} 
\caption{Probability distribution of the scaled drift magnitude $u = |K_\beta| / \beta$, weighted by Langevin time, at $\beta U = 0.5$, $2$, $10$, and $20$ for all eleven chemical potentials. 
The black lines show $e^{-u}$ as a visual guide. 
Bins with fewer than ten entries are omitted.} 
\label{fig:driftdist} 
\end{figure} 

To compare the drift distributions at different temperatures, we remove the overall factor of $\beta$ in eq. \eqref{eq:drift} and define the scaled drift magnitude $u = |K_\beta| / \beta$. 
Figure \ref{fig:driftdist} shows its probability distribution $P(u)$ at the four temperatures for all chemical potentials considered. 
As in eq. \eqref{eq:average}, each measurement is weighted by the corresponding Langevin step. 

At $\beta U = 0.5$, the measured distributions fall steeply over the resolved range of drift magnitudes. At $\beta U=2$, the distributions develop slowly decaying tails at all eleven chemical potentials.
The tails are consistent with a power law over the measured range.
At $\beta U = 10$ and $20$, the drift distributions develop longer tails at chemical potentials within the interval $- U / 2 < \mu < 3 U / 2$, where multiple complex saddles
contribute at low temperature. 
Outside this interval, the distributions at $\mu / U = - 1$ and $2$ continue to fall steeply. 
The occurrence of larger drifts at low temperature is consistent with the concentration of the sampled fields near the determinant zeros illustrated in figure \ref{fig:geometry}. 

\subsection{Comparison with the exact solution} 
\label{sec:directresults} 

\begin{figure}[htbp] 
\centering 
\includegraphics[width=\textwidth]{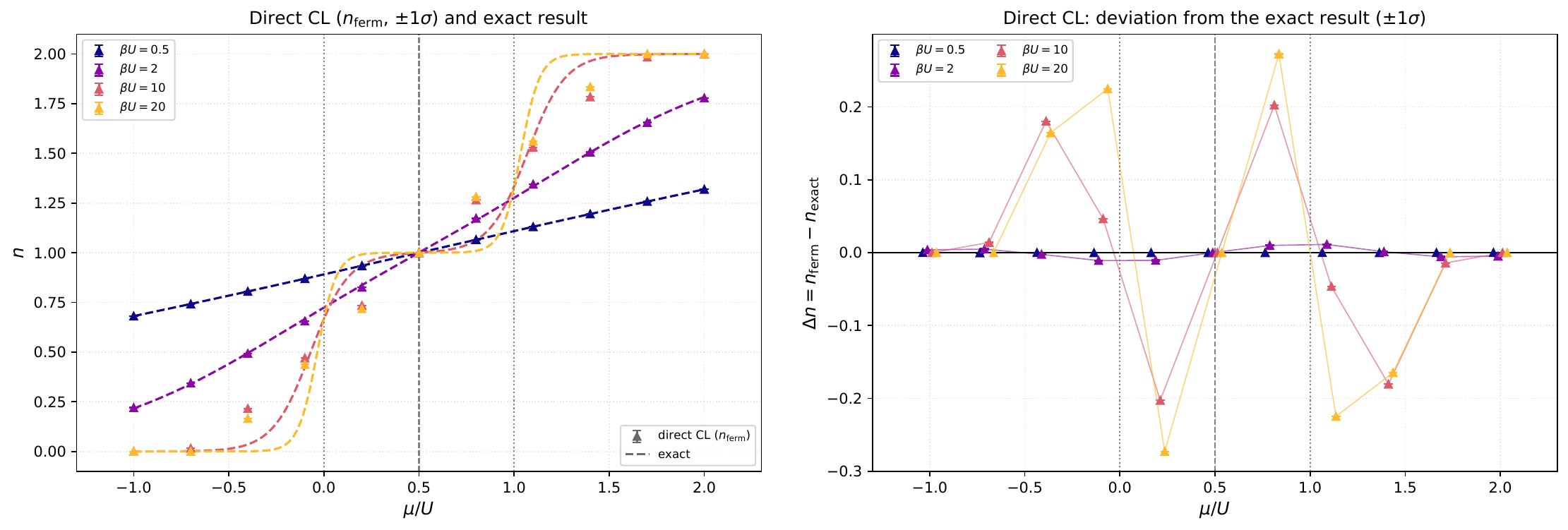} 
\caption{Density obtained from direct CL using $\nferm$ at $\beta U = 0.5$, $2$, $10$, and $20$, together with the exact results (left) and the signed residuals $\Delta n$ (right). 
The vertical guides mark $\mu / U = 0$, $1/2$, and $1$.} 
\label{fig:directn} 
\end{figure}

\begin{figure}[htbp] 
\centering 
\includegraphics[width=\textwidth]{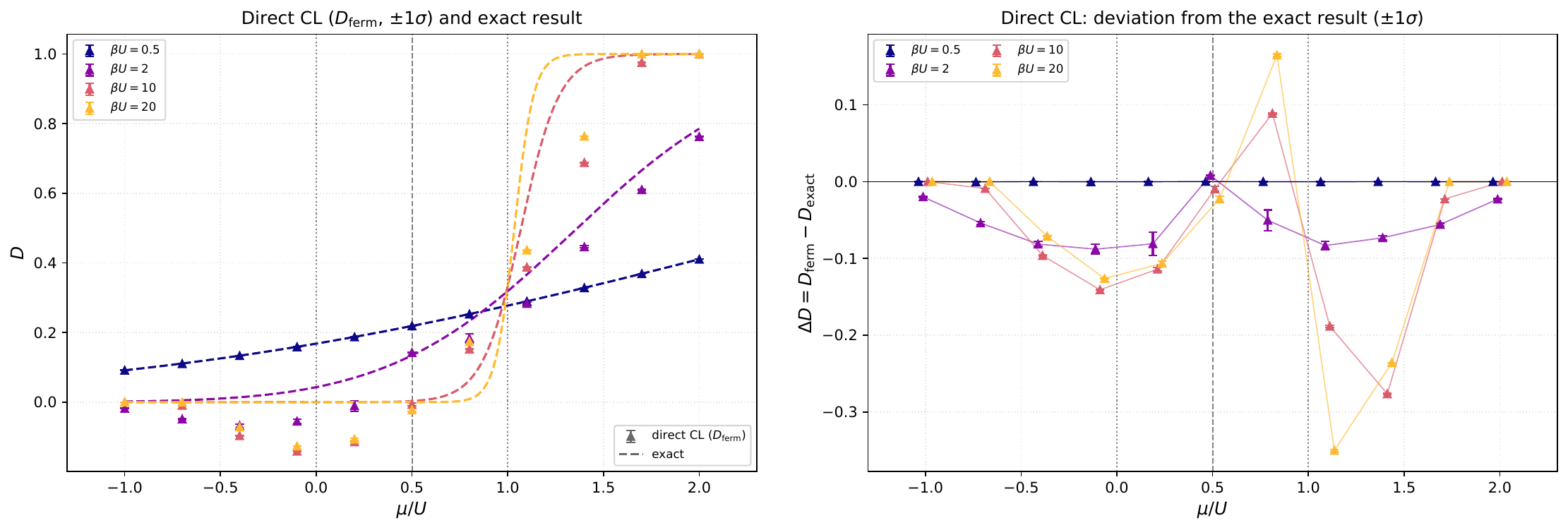} 
\caption{Double occupancy from direct CL (left) and the signed residuals (right).
The curves in the left panel give the exact results.
Filled symbols show the fermionic estimates at all four temperatures.}
\label{fig:directD} 
\end{figure}

Figures~\ref{fig:directn} and~\ref{fig:directD} compare the fermionic estimates with the exact thermal averages.
For double occupancy, we also show the moment estimate at $\beta U=2$, where the two observables give different indications of the accuracy of direct CL.
At $\beta U = 0.5$, both observables follow their exact curves over the range of chemical potentials considered. 

At $\beta U=2$, the density still follows the shape of the exact curve.
For example, at $\mu/U=-0.1$ the fermionic estimate is $0.6559\pm0.0004$, compared with $0.6667$ exactly.
The relative deviation is below $2\%$, although it exceeds the statistical uncertainty.
At the same point, the fermionic estimate of double occupancy is $-0.055\pm0.007$ and has the wrong sign, since the exact value is $0.0333$.

Thus the small relative deviation of the density conceals a much larger error in double occupancy.
The slowly decaying drift distributions in figure~\ref{fig:driftdist} give an independent reason for caution.
Mandl found a related dependence on the observable in this model with imaginary noise \cite{Mandl:2026ebc}.
In that study, the density could be reproduced while higher field moments remained incorrect.

At $\beta U = 10$ and $20$, the density obtained from direct CL fails to reproduce the occupation plateaus of the exact solution. 
The residuals change sign across the occupation steps and reach magnitudes of about 0.27 at $\beta U = 20$. 
Some estimates of double occupancy become negative, outside the physical range $0 \leq D \leq 1$ for the probability of finding both spin states occupied. 

The behavior of the density at low temperature is consistent with the semiclassical interpretation of Hayata, Hidaka, and Tanizaki \cite{Hayata:2015lzj}. 
In this description, the CL average is approximated by a sum of local averages around several saddles. 
The relative phases of the saddle weights are absent from this sum. 
As discussed in section \ref{sec:complexfield}, omitting these phases in eq. \eqref{eq:saddlesum} gives a density that approaches $\mu / U + 1 / 2$ at low temperature for
$- U / 2 < \mu < 3 U / 2$, away from the endpoints \cite{Tanizaki:2015rda}. 
This linear dependence misses the occupation steps of the exact solution as visible in figure \ref{fig:directn}. 

\subsection{Choice of reference ensemble} 
\label{sec:referenceensemble} 

We denote the inverse temperatures of the reference
and target ensembles by $\beta_0$ and $\beta$,
respectively. Of the four temperatures shown in
figure~\ref{fig:driftdist}, only $\beta U=0.5$
exhibits steeply falling drift distributions at all
eleven chemical potentials. Additional simulations
at intermediate values of $\beta U$ (not shown)
indicate that tails consistent with a power-law
decay already appear at $\beta U=0.75$ for most
of the chemical potentials considered. We therefore
choose $\beta_0 U=0.5$ as our main reference and
examine the accuracy of both observables at this
temperature.

To check this choice, we compare the two estimators of each observable on the reference trajectories and then examine their deviations from the exact thermal values. For the density, eqs.~\eqref{eq:fermobs}, \eqref{eq:sd} and~\eqref{eq:drift} give the pointwise identity $\nferm(z;\beta)-\nmom(z)=-\ii K_\beta(z)/\beta$.
Averaging along the continuous Langevin evolution gives
\begin{equation} 
\langle \nferm \rangle_{\rm CL} - \langle \nmom \rangle_{\rm CL} = - \frac{\ii}{\beta} \langle K_\beta \rangle_{\rm CL} = - \frac{\ii}{\beta} \frac{\dd \langle z \rangle_{\rm CL}}{\dd \theta}. 
\label{eq:ndiff} 
\end{equation} 
At stationarity, provided the averages exist, the mean drift vanishes, satisfying the lowest Schwinger--Dyson relation \cite{Aarts:2011ax}. 
The two density estimators therefore have equal expectation values, although eq. \eqref{eq:ndiff} does not determine their common value. 
The comparison of the double-occupancy estimators provides a further consistency check involving the second moment of the auxiliary field. 

\begin{figure}[htbp] 
\centering 
\includegraphics[width=\textwidth]{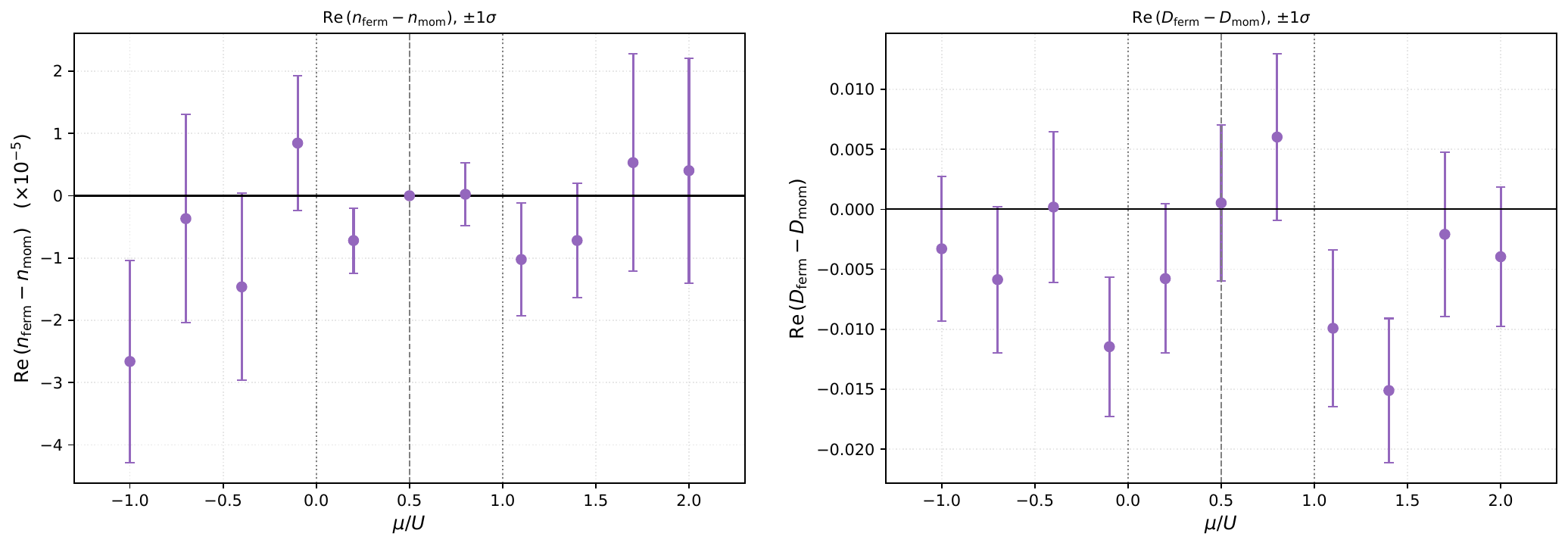} 
\caption{Real parts of the paired differences between the fermionic and moment estimators of the density (left) and double occupancy (right) at $\beta_0 U = 0.5$. 
Both estimators are evaluated on the same trajectories. 
The horizontal lines mark zero.} 
\label{fig:refdiff} 
\end{figure}

Figure \ref{fig:refdiff} shows the real parts of the paired differences between the fermionic and moment estimators at $\beta_0 U = 0.5$. 
For both observables, the differences fluctuate around zero over the range of chemical potentials considered. 
The statistical uncertainties in the paired differences are considerably larger for double occupancy than for the density. 

\begin{figure}[htbp] 
\centering 
\includegraphics[width=\textwidth]{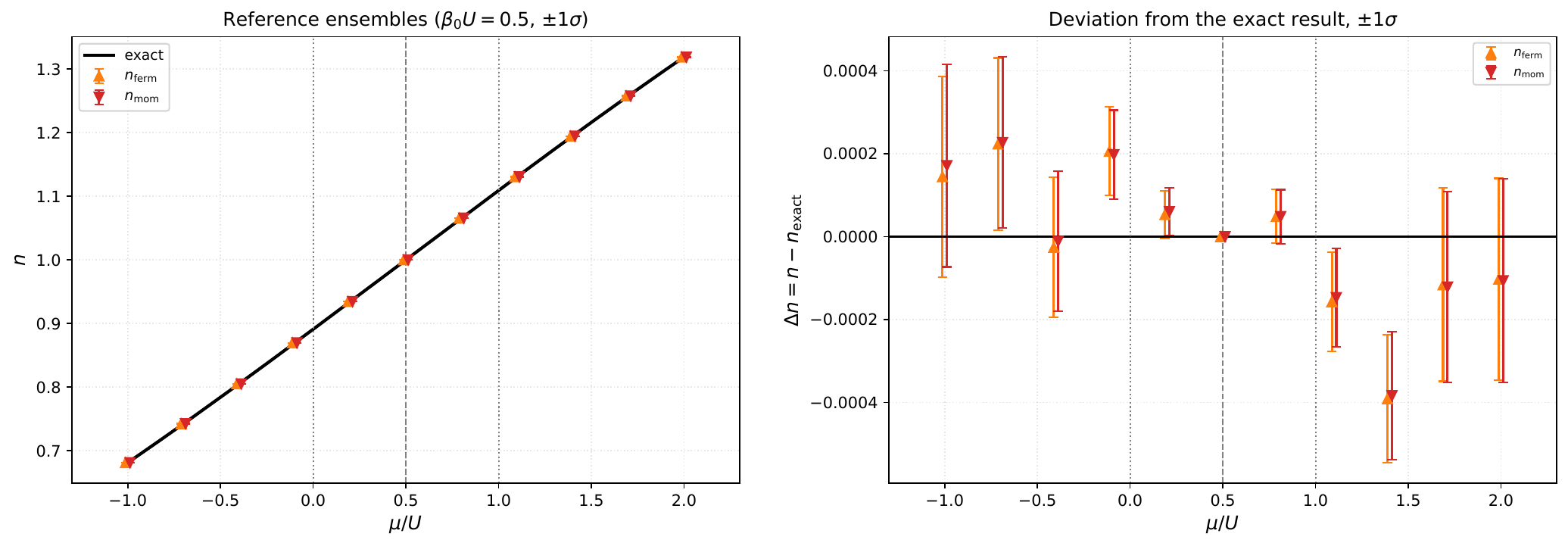} 
\caption{Density obtained from the fermionic and moment estimators at $\beta_0 U = 0.5$, together with the exact result (left) and the signed residuals $\Delta n$ (right).} 
\label{fig:ref} 
\end{figure}

\begin{figure}[htbp] 
\centering 
\includegraphics[width=\textwidth]{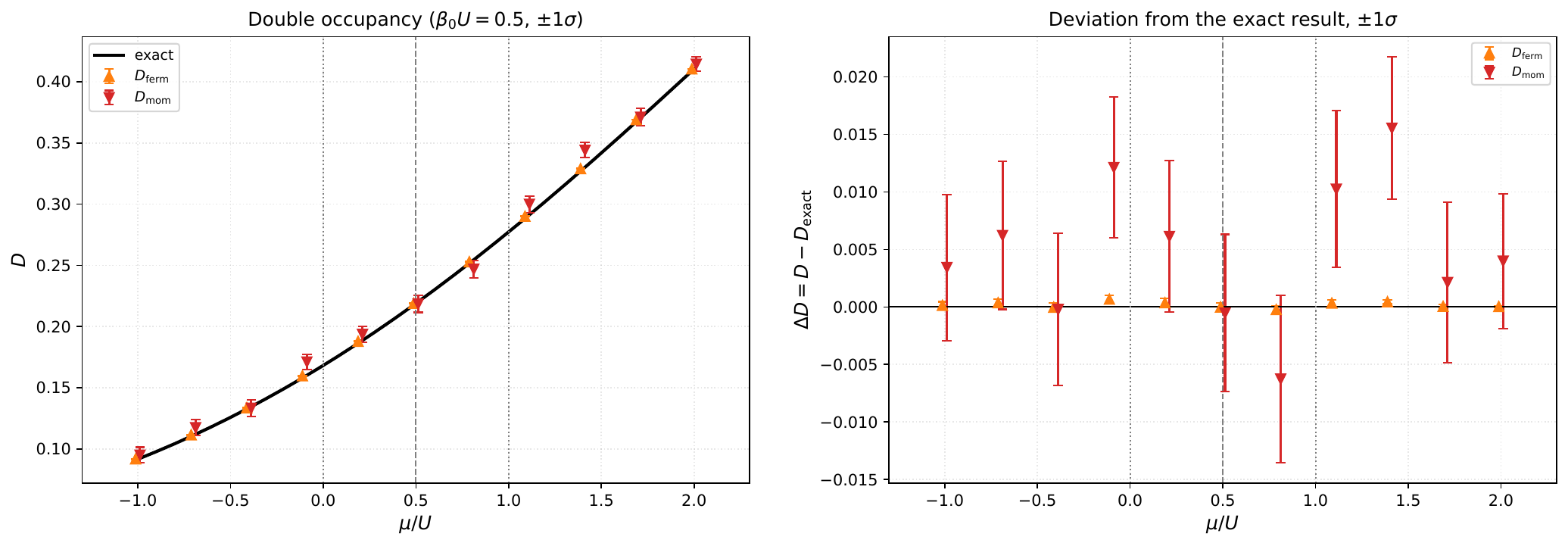} 
\caption{Double occupancy obtained from the fermionic and moment estimators at $\beta_0 U = 0.5$, together with the exact result (left) and the signed residuals $\Delta D$ (right).} 
\label{fig:refD} 
\end{figure}

To assess the accuracy of the individual estimates, we compare them with the exact thermal averages in figures \ref{fig:ref} and \ref{fig:refD}. 
The right panels show the signed residuals defined in eq. \eqref{eq:residuals}. 
For the density, the two estimators give comparable deviations from the exact solution. 
For double occupancy, however, the fermionic estimates generally lie closer to the exact curve and have smaller statistical uncertainties than the moment estimates. 

To understand this difference, we examine how fluctuations of the auxiliary field enter the two estimators. 
Writing $z = x + \ii y$, eq. \eqref{eq:sd} gives 
\begin{equation} 
\Real \langle \nmom \rangle_{\rm CL} = \frac{\langle y \rangle_{\rm CL}}{U}, \qquad 
\Real \langle \Dmom \rangle_{\rm CL} = \frac{1}{2 \beta U} + \frac{\langle y^2 \rangle_{\rm CL} - \langle x^2 \rangle_{\rm CL}}{2 U^2} 
- \frac{\langle y \rangle_{\rm CL}}{2 U}. 
\label{eq:momcomponents} 
\end{equation} 
At the reference temperature, the distribution of the auxiliary field is localized in the imaginary direction but extends over a relatively wide range in the real direction, as illustrated in figure \ref{fig:geometry} at $\mu / U = 0.2$. 
While the real part of the moment estimator for the density depends only on $y$, the determination of double occupancy requires an accurate estimate of $\langle x^2 \rangle$. 
Furthermore, as the temperature increases, the Gaussian factor in eq. \eqref{eq:integrand} broadens, and the growing contribution $1 / (2 \beta U)$ in eq. \eqref{eq:momcomponents} must be compensated by the second field moment to recover a finite double occupancy. 
The fermionic estimator has a different high-temperature behavior. 
For $|\beta v(z)| \ll 1$, expanding eq. \eqref{eq:fermobs} gives 
\begin{equation} 
\Real \Dferm = \frac14 + \frac{\beta}{4} \left(\mu + \frac U2 - y \right) + \frac{\beta^2}{16} 
\left[\left(\mu + \frac U2 - y\right)^2 - x^2\right] + \mathcal{O}\left(|\beta v(z)|^3\right). 
\label{eq:Dfermexpansion} 
\end{equation} 
For fixed $z$, $\Dferm$ approaches the exact high-temperature limit $1/4$ directly. 
Its leading dependence on $x^2$ scales as $\beta^2$, whereas the coefficient of $x^2$ in $\Dmom$ is independent of temperature. 
The weaker sensitivity of $\Dferm$ to fluctuations in the real direction at high temperature provides a possible explanation for the smaller residuals and statistical uncertainties observed in figure \ref{fig:refD}. 
The expansion in eq. \eqref{eq:Dfermexpansion} does not apply near the determinant zeros, where $\Dferm$ has double poles. 
At half filling, $\mu = U / 2$, the real parts of both density estimators are identically unity on the invariant line $z = x + \ii U$, irrespective of the distribution of $x$ along this line. 
Double occupancy remains sensitive to this distribution. 
In particular, the second moment of $\Dferm$ diverges under the exact measure on the invariant line, and the corresponding statistical uncertainty should be interpreted
with caution (appendix \ref{app:half}).

\section{Temperature reweighting} 
\label{sec:rw} 

Direct CL misses the low-temperature occupation plateaus, whereas at $\beta_0 U=0.5$ both observables follow their exact curves.
We therefore use trajectories generated at this higher temperature and adjust the weight of each configuration to the target temperature.
We consider $\beta U=5$, $10$, $15$ and $20$, and compare two choices of reference at the fixed target $\beta U=15$.

\subsection{Reweighting identity, phases, and overlap} 
\label{sec:rwmethods} 

Reweighting reuses configurations generated at one parameter value to estimate expectation values at another \cite{Ferrenberg:1988yz, Ferrenberg:1989ui}. 
At finite density, it has been used to change the chemical potential and, in multiparameter form, the coupling as well \cite{Barbour:1997ej, Fodor:2001au}. 
Following the reweighting prescription for CL trajectories \cite{Bloch:2017ods}, we vary $\beta$ at fixed $U$ and $\mu$.
Evaluating both actions at the same auxiliary field $z$ gives the ratio of weights 
\begin{equation} 
W(z) = e^{- [S_\beta(z) - S_{\beta_0}(z)]} =  e^{- (\beta - \beta_0) z^2 / (2 U)} 
\left[\frac{1 + e^{\beta v(z)}}{1 + e^{\beta_0 v(z)}}\right]^2. 
\label{eq:rw} 
\end{equation} 
On the original contour $W(x) \, e^{- S_{\beta_0}(x)} = e^{- S_\beta(x)}$, so 
\begin{equation} 
\frac{\langle O_\beta W \rangle_{\beta_0}}{\langle W \rangle_{\beta_0}} = \frac{\int\dd x \, O_\beta(x) e^{- S_\beta(x)}}
{\int\dd x \, e^{- S_\beta(x)}} = \langle O_\beta \rangle_\beta, \qquad 
\langle W \rangle_{\beta_0} = \frac{Z(\beta)}{Z(\beta_0)} \sqrt{\frac{\beta_0}{\beta}}. 
\label{eq:rwidentity} 
\end{equation} 
The square root in the mean weight comes from the normalization of the Gaussian integral in eq. \eqref{eq:S}. A change of integration variable could match either the Gaussian widths or the periods of the fermion factors.
We keep $z$ fixed so that both actions are evaluated in the same field coordinate, and the reference and target poles lie on the same line, $\Imag z=\mu+U/2$.
Only their spacing changes with temperature.

On the saved configurations $z_k$ of the reference ensemble we evaluate \cite{Bloch:2017ods} 
\begin{equation} 
\widehat O^{\mathrm{CL}}_{\beta \leftarrow \beta_0} = \frac{\sum_k \omega_k O_\beta(z_k)}{\sum_k \omega_k}, \qquad 
\omega_k = \epsilon_k W(z_k). 
\label{eq:rwestimate} 
\end{equation} 
Applying eq. \eqref{eq:average} separately to $W O_\beta$ and $W$ gives the same normalization $\sum_k \epsilon_k$ in both averages. 
It cancels in their ratio, leaving the weights $\omega_k$ in eq. \eqref{eq:rwestimate}. 
We use the step size of the reference process at the saved field $z_k$. 
We evaluate each estimator at the target temperature. 
In particular, the $U / \beta$ term in $\Dmom$ contains the target $\beta$, while $\nmom$ is unchanged on each configuration. 
We retain the complex numerator and denominator until after division. 
Estimates at different targets are correlated since they use the same trajectories. The ratio in eq.~\eqref{eq:rwestimate} depends on how well the reference trajectories sample the configurations that contribute to the target averages.
We assess this overlap by examining the distribution of weight magnitudes and separately examining the cancellations between their phases.

\paragraph{Dependence on the estimator.} 
The factors of $1 + e^{\beta v(z)}$ in eq. \eqref{eq:rw} cancel the denominators of the fermionic estimators in eq. \eqref{eq:fermobs}. 
The two products entering the reweighted numerators are 
\begin{equation} 
\begin{aligned} 
W(z) \, \nferm(z; \beta) &= e^{- (\beta - \beta_0) z^2 / (2 U)} \frac{2 e^{\beta v(z)}[1 + e^{\beta v(z)}]}{[1 + e^{\beta_0 v(z)}]^2}, \\ 
W(z) \, \Dferm(z; \beta) &= e^{- (\beta - \beta_0) z^2 / (2 U)} \frac{e^{2 \beta v(z)}}{[1 + e^{\beta_0 v(z)}]^2}. 
\end{aligned} 
\label{eq:cancellednumerators} 
\end{equation} 
The target poles cancel in these products wherever the reference determinant is nonzero. 
Poles due to the reference determinant can remain. 
Even at a shared zero, where the pole of $W$ cancels, $W \Dferm$ has a double pole. 

For double occupancy, only the doubly occupied sector contributes to $W \Dferm$. 
In $W \Dmom$, all three terms in $[1 + e^{\beta v(z)}]^2$ are present. 
On the original contour, we can evaluate each term separately. At fixed occupation $n$, we use the average in eq.~\eqref{eq:sectoraverage}, now displaying the target inverse temperature explicitly, to obtain
\begin{equation} 
\langle \Dmom \rangle_{n, \beta} = \frac{U / \beta - \langle x^2 \rangle_{n, \beta}}{2 U^2} + \frac{\ii \langle x \rangle_{n, \beta}}{2 U} 
= \frac{n (n - 1)}{2}. 
\label{eq:rwsector} 
\end{equation} 
The empty and singly occupied sectors thus each give zero after integration. 
In a finite sample, the cancellation within each sector may be incomplete. 
The residual contributions can be appreciable compared with the signal from the doubly occupied sector when the exact double occupancy is small. 

A similar distinction holds for the density. 
The empty sector is absent from $W \nferm$, whereas its contribution to $W \nmom$ vanishes only on averaging. 
At the other end of the density range, when $|e^{\beta v(z)}| \gg 1$, the two products in eq. \eqref{eq:cancellednumerators} approach $2 W$ and $W$, respectively. 
If these configurations dominate the sums, fluctuations common to the numerator and denominator largely cancel in the ratio. 
The precision of the two estimators can therefore differ even on the same trajectories. 

\paragraph{Phase cancellations and statistical precision.}

As discussed in section~\ref{sec:complexfield},
interference among the contributions of different
saddles is essential for recovering the occupation
steps at low temperatures. In temperature reweighting,
the relative phases of the target and reference
weights enter through the reweighting factor $W$.
Cancellations between contributions with different
phases can make the denominator in
eq.~\eqref{eq:rwestimate} difficult to determine
accurately
\cite{Hayata:2015lzj,Ejiri:2004yw,Hasenfratz2008,
Finkenrath:2012cz,Finkenrath2013}.

The connection with the saddle-point analysis is
particularly simple on the pole line
$z=x+\ii(\mu+U/2)$, where $v(z)=\ii x$.
Using $1+e^{\ii\beta x}
=2e^{\ii\beta x/2}\cos(\beta x/2)$ in
eq.~\eqref{eq:rw}, we obtain
\begin{equation}
\begin{aligned}
W\bigl(x+\ii(\mu+U/2)\bigr)
&=\exp\left[\frac{\beta-\beta_0}{2U}
\left((\mu+U/2)^2-x^2\right)\right]\\
&\quad\times
\left[\frac{\cos(\beta x/2)}
{\cos(\beta_0 x/2)}\right]^2
e^{-\ii(\beta-\beta_0)(\mu/U-1/2)x}.
\end{aligned}
\label{eq:Wpole}
\end{equation}
Writing $W=|W|e^{-\ii\varphi}$, the change
in $\varphi$ over one target pole spacing $2\pi/\beta$
along the pole line is
$2\pi(\mu/U-1/2)(1-\beta_0/\beta)$.
For $\beta\gg\beta_0$, this approaches
$2\pi(\mu/U+1/2)$ modulo $2\pi$, in agreement with
the difference between the imaginary parts of
neighboring saddle actions in
eq.~\eqref{eq:saddleactions}. Thus, near $\mu=0$
and $\mu=U$, where the ground-state occupation
changes, contributions separated by one such
spacing have nearly opposite phases, whereas
at half filling all nonzero weights on the pole
line have the same phase.

At $\mu/U=0.2$, figure~\ref{fig:geometry}
shows that the configurations generated by direct
CL at $\beta U=20$ are concentrated close to the
pole line. At the reference temperature
$\beta_0 U=0.5$, however, the configurations
are concentrated around the leading saddle in
a narrow band above this line. Since reweighting
uses the reference trajectories, the extent of
the phase cancellations cannot be inferred from
eq.~\eqref{eq:Wpole} alone.

The statistical precision of reweighting
depends on both the phases and the magnitudes of
the complex weights. To characterize these two
effects, we define the mean phase magnitude
$\Phi$ and the effective sample size $\Neff$,
\begin{equation}
\Phi=\frac{\left|\sum_k\omega_k\right|}
{\sum_k|\omega_k|},
\qquad
\Neff=\frac{\left(\sum_k|\omega_k|\right)^2}
{\sum_k|\omega_k|^2}.
\label{eq:rwphaseess}
\end{equation}
The quantity $\Phi$ equals unity when
all nonzero weights have the same phase and
approaches zero as the cancellations become
increasingly severe. The effective sample size
$\Neff$ measures how evenly the weight magnitudes
are distributed among the sampled configurations
\cite{Martino2017,Elvira2022}. For $M$ saved
measurements, $\Neff$ ranges from unity when a
single configuration carries all the weight to
$M$ when all weights have equal magnitudes.
Since $\Neff$ depends on the measurement frequency
and does not account for correlations along a
Langevin trajectory, we do not use it to estimate
statistical uncertainties.

To examine how accurately the
normalization required for reweighting is
determined, we compare the measured mean
weight with its exact value obtained from
eq.~\eqref{eq:rwidentity}. We define
\begin{equation}
R_W=\frac{\widehat{\langle W\rangle}_{\mathrm{CL}}}
{\langle W\rangle_{\beta_0}},
\qquad
\widehat{\langle W\rangle}_{\mathrm{CL}}
=\frac{\sum_k\epsilon_k W(z_k)}
{\sum_k\epsilon_k}.
\label{eq:rwnorm}
\end{equation}
If the reference CL ensemble reproduces
the exact expectation value of $W$, then $R_W$
approaches unity in the limit of infinite
statistics.

\begin{figure}[htbp]
\centering
\includegraphics[width=0.49\textwidth]
{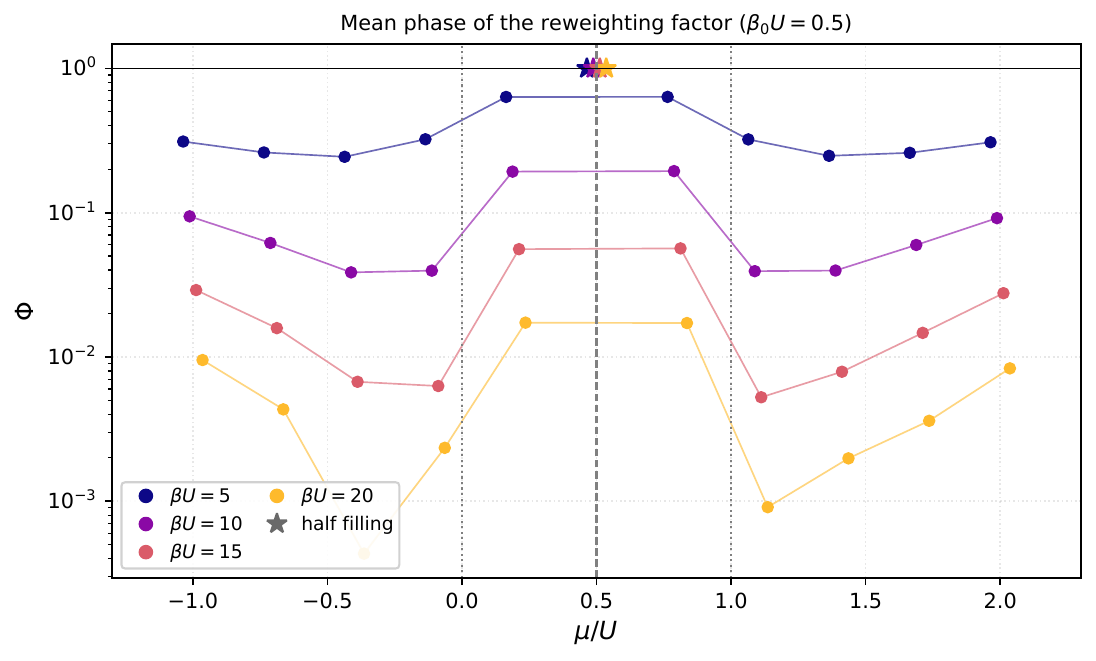}\hfill
\includegraphics[width=0.49\textwidth]
{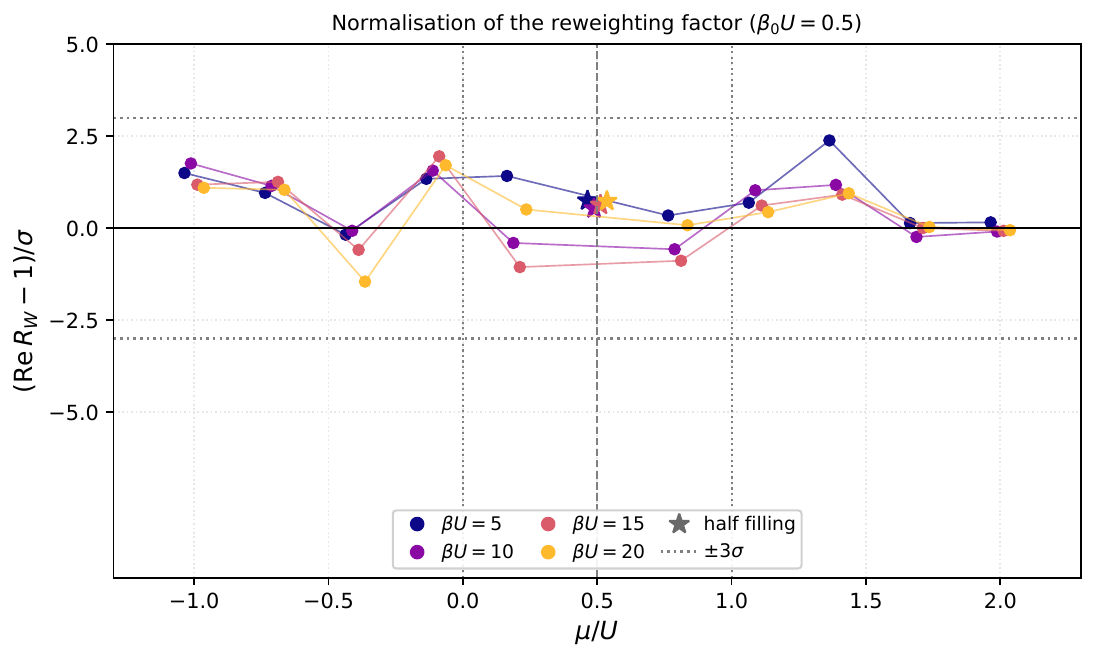}
\caption{Reweighting from
$\beta_0 U=0.5$ to the four target temperatures.
The left panel shows the mean phase magnitude
$\Phi$ on a logarithmic scale. The stars mark
half filling, where $\Phi=1$ at all four targets.
The right panel shows $\Real R_W$. The horizontal line
marks the exact normalization. The symbols are
offset horizontally for clarity.}
\label{fig:overlap}
\end{figure}

The left panel of figure~\ref{fig:overlap}
shows that, away from half filling, $\Phi$ decreases
as the target temperature falls. At each target,
the phase cancellations are weaker on the singly
occupied plateau than in the vicinity of the
occupation steps. This dependence on the chemical
potential becomes particularly pronounced at
$\beta U=20$, where $\Phi$ is approximately
$1.7\times10^{-2}$ at both $\mu/U=0.2$ and $0.8$,
but falls below $10^{-3}$ at $\mu/U=-0.4$ and
$1.1$. The approximate reflection symmetry of
$\Phi$ about $\mu=U/2$ is consistent with the
particle--hole symmetry of the model.

The right panel of figure~\ref{fig:overlap}
shows that the normalization is generally
determined more precisely where the phase
cancellations are weaker. At $\beta U=20$ and
$\mu/U=0.2$, for example, we obtain
$\Real R_W=1.019\pm0.037$, compared with
$0.29\pm0.49$ at $\mu/U=-0.4$ and
$2.79\pm1.05$ at $\mu/U=-0.1$.
Although all three estimates lie within two
standard errors of unity, the larger uncertainties
at the latter two chemical potentials place a
much weaker constraint on the accuracy of the
normalization. When the denominator becomes
comparable with its statistical fluctuations,
both the reweighted estimates and their quoted
uncertainties can become unreliable.

Half filling illustrates a separate
limitation of temperature reweighting. On the
invariant line $z=x+\ii U$, eq.~\eqref{eq:Wpole}
gives $W\geq0$ wherever the weight is defined,
and hence $\Phi=1$. Despite the absence of phase
cancellations, the second moment of $W$ diverges
under the exact reference measure on this line
for all four targets, since $\beta/\beta_0$ is
an even integer in each case for
$\beta_0 U=0.5$ (appendix~\ref{app:half}).
The density is fixed by symmetry, whereas the
statistical uncertainties of the reweighted
double occupancy should be interpreted with
caution.

\subsection{Reweighted complex Langevin results}
\label{sec:rwresults}

\begin{figure}[htbp]
\centering
\includegraphics[width=\textwidth]
{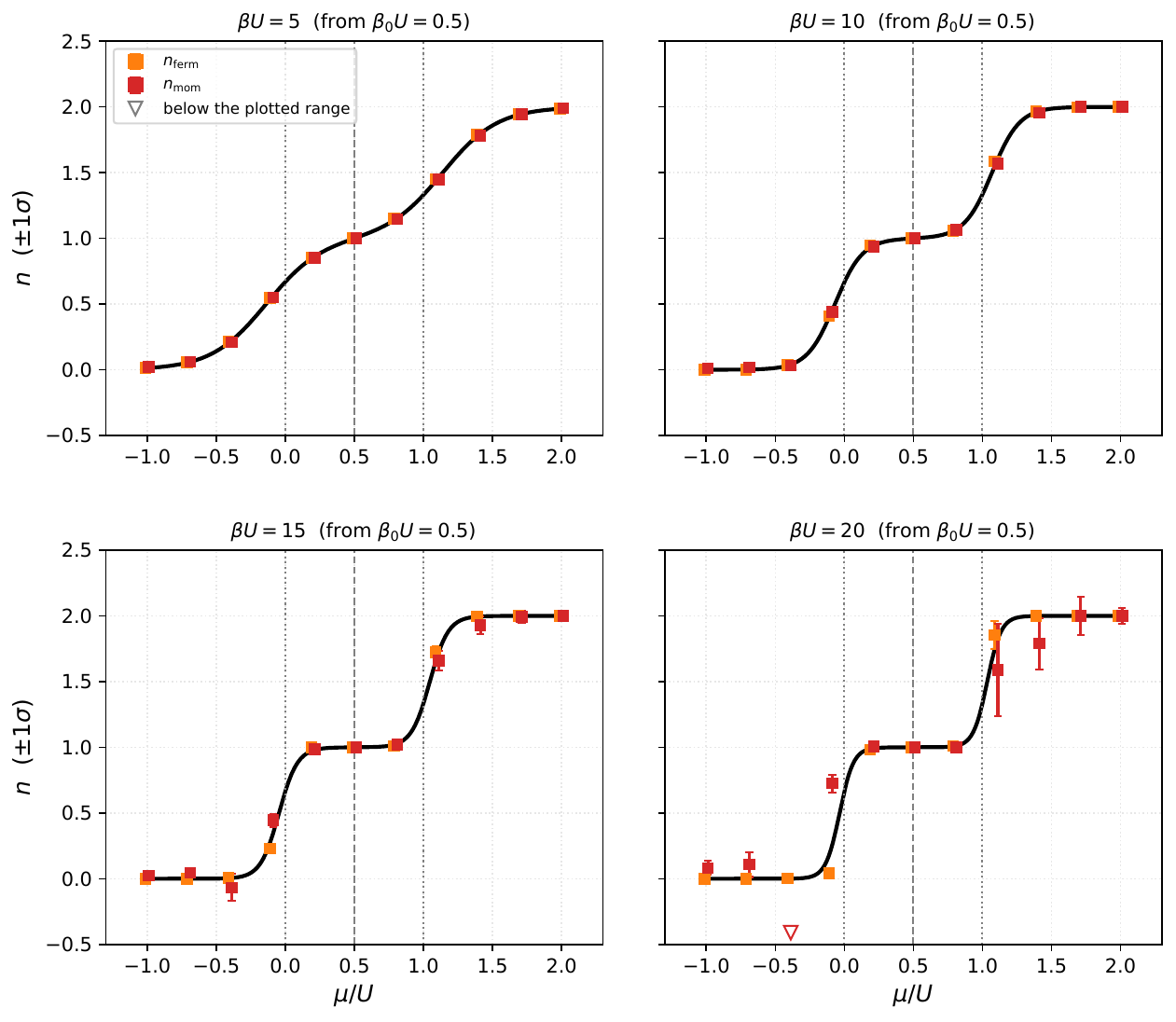}
\caption{Density reweighted from $\beta_0 U=0.5$
to the four target temperatures.
The orange and red squares denote the
fermionic and moment estimates, respectively,
and the black curves show the exact thermal
density. The open triangle marks the moment
estimate below the plotted range at $\beta U=20$
and $\mu/U=-0.4$.}
\label{fig:rwgrid}
\end{figure}

\begin{figure}[htbp]
\centering
\includegraphics[width=\textwidth]
{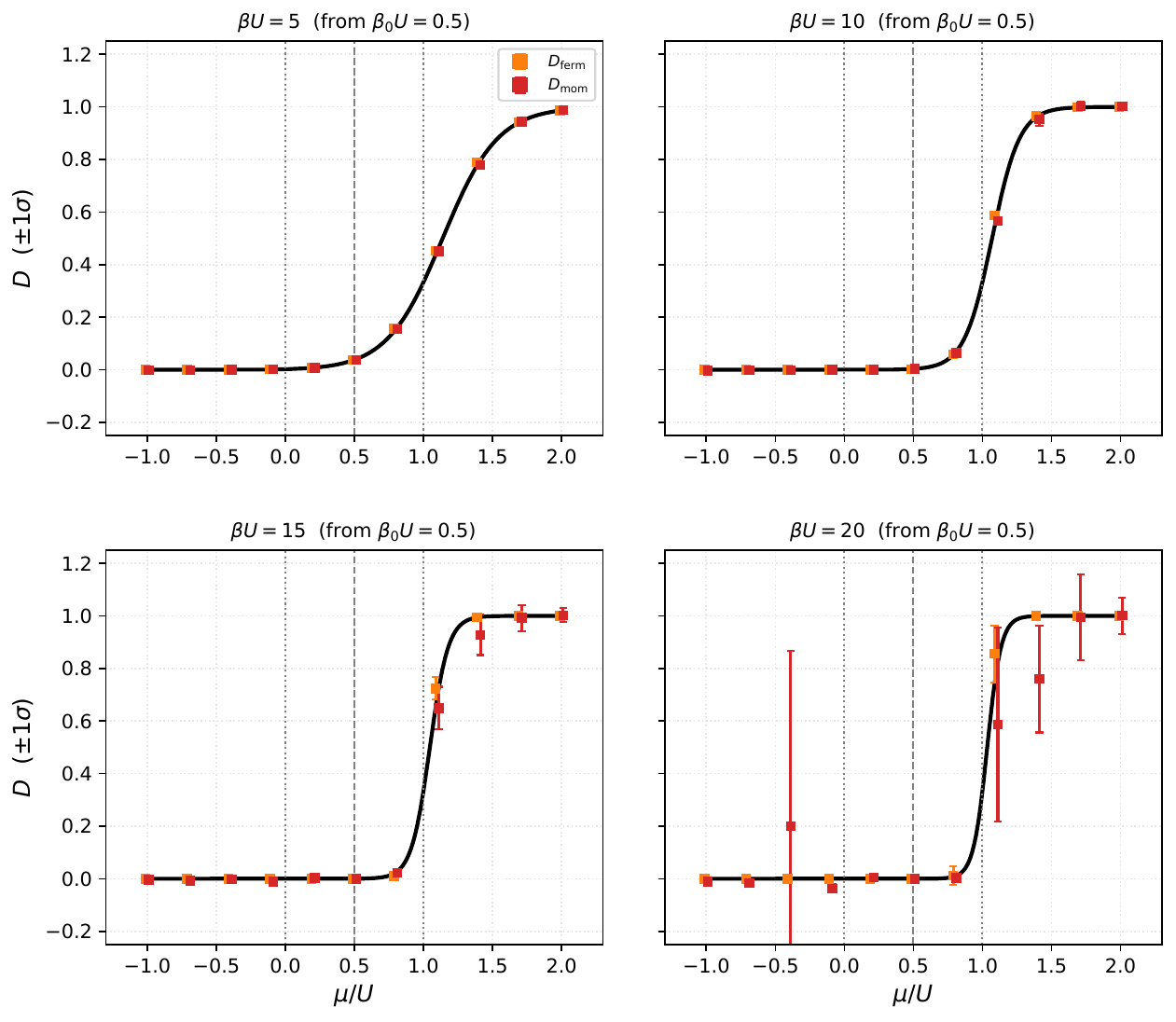}
\caption{Double occupancy reweighted from
$\beta_0 U=0.5$ to the same targets as in
figure~\ref{fig:rwgrid}, with the same conventions.
At half filling, the uncertainty in double
occupancy should be interpreted with caution
(section~\ref{sec:rwmethods}).}
\label{fig:rwgridD}
\end{figure}

Figures~\ref{fig:rwgrid} and~\ref{fig:rwgridD}
show the reweighted density and double occupancy,
respectively, for all four targets. The signed
residuals are shown in figure~\ref{fig:rwres}
in appendix~\ref{app:refplots}.

At $\beta U=5$ and $10$, both estimators
of the density and double occupancy follow the
exact thermal curves over the range of chemical
potentials considered. As the temperature
decreases, the two steps in the density become
more pronounced, with a plateau developing around
half filling. The corresponding suppression of
double occupancy on this plateau and its rapid
increase near $\mu=U$ are also reproduced by
reweighting.

The improvement over direct CL is
particularly clear at $\beta U=10$. While direct
CL fails to reproduce the occupation plateaus
and gives negative estimates of double occupancy
at several chemical potentials
(figures~\ref{fig:directn} and~\ref{fig:directD}),
reweighting recovers the chemical-potential
dependence of both observables. At $\mu/U=1.1$,
for example, the fermionic estimate of double
occupancy increases from $0.388\pm0.001$ in
direct CL to $0.587\pm0.011$ after reweighting,
compared with the exact value $0.576$.
The corresponding reweighted moment estimate
is $0.565\pm0.012$.

At $\beta U=15$, the reweighted estimates
continue to reproduce the formation of the
occupation plateaus. Both estimates of double
occupancy follow the increasingly sharp transition
between the singly and doubly occupied regimes,
although their statistical uncertainties grow
near $\mu=U$. At $\mu/U=1.1$, the fermionic and
moment estimates are $0.724\pm0.043$ and
$0.649\pm0.081$, respectively, compared with
the exact value $0.691$.

The loss of precision near the
occupation steps is accompanied by stronger
phase cancellations. At $\beta U=15$, the mean
phase magnitude $\Phi$ decreases from about
$5.6\times10^{-2}$ at $\mu/U=0.2$ and $0.8$
to $6.3\times10^{-3}$ and $5.3\times10^{-3}$
at $\mu/U=-0.1$ and $1.1$, respectively
(figure~\ref{fig:overlap}). At $\mu/U=-0.1$,
the two density estimates lie on opposite sides
of the exact value $0.309$. We obtain
$0.230\pm0.029$ from $\nferm$ and
$0.445\pm0.050$ from $\nmom$.

At $\beta U=20$, reweighting still
improves both observables on the singly occupied
plateau. At $\mu/U=0.2$ and $0.8$, the absolute
deviation of the density from the exact result
decreases from about $0.27$ for direct CL to
less than $0.016$ for either reweighted estimator.

For double occupancy at $\mu/U=0.8$,
direct CL gives $0.1739\pm0.0014$ with $\Dferm$
and $0.17497\pm0.00015$ with $\Dmom$.
Reweighting gives $0.011\pm0.036$ and
$0.0030\pm0.0045$, respectively, compared with
the exact value $0.0091$. Although the statistical
uncertainties increase after reweighting, both
estimates lie considerably closer to the exact
result.

Near the occupation steps, however,
the stronger phase cancellations limit the
precision of both observables. At $\mu/U=-0.4$,
where $\Phi\simeq4.3\times10^{-4}$, the moment
estimate of the density is $-1.43\pm5.00$.
Near the upper occupation step, at $\mu/U=1.1$,
the fermionic and moment estimates of the density
are $1.86\pm0.11$ and $1.59\pm0.35$, respectively,
compared with the exact value $1.79$.
The corresponding estimates of double occupancy
are $0.86\pm0.11$ and $0.59\pm0.37$, compared
with the exact value $0.79$.

The density at $\mu/U=-0.1$ illustrates
a further difficulty. Here the two estimates
deviate substantially from the exact result
despite their comparatively small quoted
uncertainties. We obtain $0.041\pm0.016$ from
$\nferm$ and $0.725\pm0.067$ from $\nmom$,
while the exact density is $0.213$.
At this chemical potential,
$\Phi\simeq2.3\times10^{-3}$, and the measured
normalization has a substantial imaginary part.
We find $\Real R_W=2.79\pm1.05$ and
$\Imag R_W=2.63\pm1.11$.

To examine the effect of the denominator
on the reweighted density, we replace the measured
numerator $\widehat{\langle W n_\beta\rangle}$
by its exact contour value
$\langle W\rangle_{\beta_0}\nexact$, keeping the
measured denominator unchanged. The resulting
density is $\nexact\,\Real(1/R_W)\simeq0.040$,
close to the fermionic estimate of $0.041$.
The fluctuations in the denominator can therefore
account for most of the discrepancy in the
fermionic estimate at this point.

The same denominator also enters the
difference between the two reweighted density
estimates. Applying the pointwise identity
underlying eq.~\eqref{eq:ndiff}, we obtain
\begin{equation}
\widehat n_{\mathrm{ferm},\beta\leftarrow\beta_0}
-\widehat n_{\mathrm{mom},\beta\leftarrow\beta_0}
=-\frac{\ii}{\beta}
\frac{\sum_k\omega_k K_\beta(z_k)}
{\sum_k\omega_k}.
\label{eq:rwdensitydiff}
\end{equation}
A vanishing mean drift at the reference
temperature does not imply that the weighted
mean of the target drift vanishes. Furthermore,
when the denominator is poorly determined, its
fluctuations can affect both the difference
between the estimators and the uncertainty
assigned to it (appendix~\ref{app:rwpair}).
The separation of the two density estimates at
$\mu/U=-0.1$ therefore illustrates the statistical
limitations of temperature reweighting with the
available trajectories. It does not by itself
establish incorrect convergence of the reference
CL process.

\subsection{Dependence on the reference at fixed
\texorpdfstring{$\beta U = 15$}{beta U = 15}}
\label{sec:rwcomparison}

To examine how the choice of reference
temperature affects the reweighted estimates, we
compare the two references $\beta_0 U=0.4$ and $0.5$
at the fixed target $\beta U=15$.
For both ensembles we use the same step-size cap,
$\bar\epsilon=5\times10^{-5}$, and 100 chains with
$2\times10^6$ thermalization and $10^7$ production
updates per chain. The measurement interval is
100 updates in each case.

\begin{figure}[htbp]
\centering
\includegraphics[width=0.48\textwidth]
{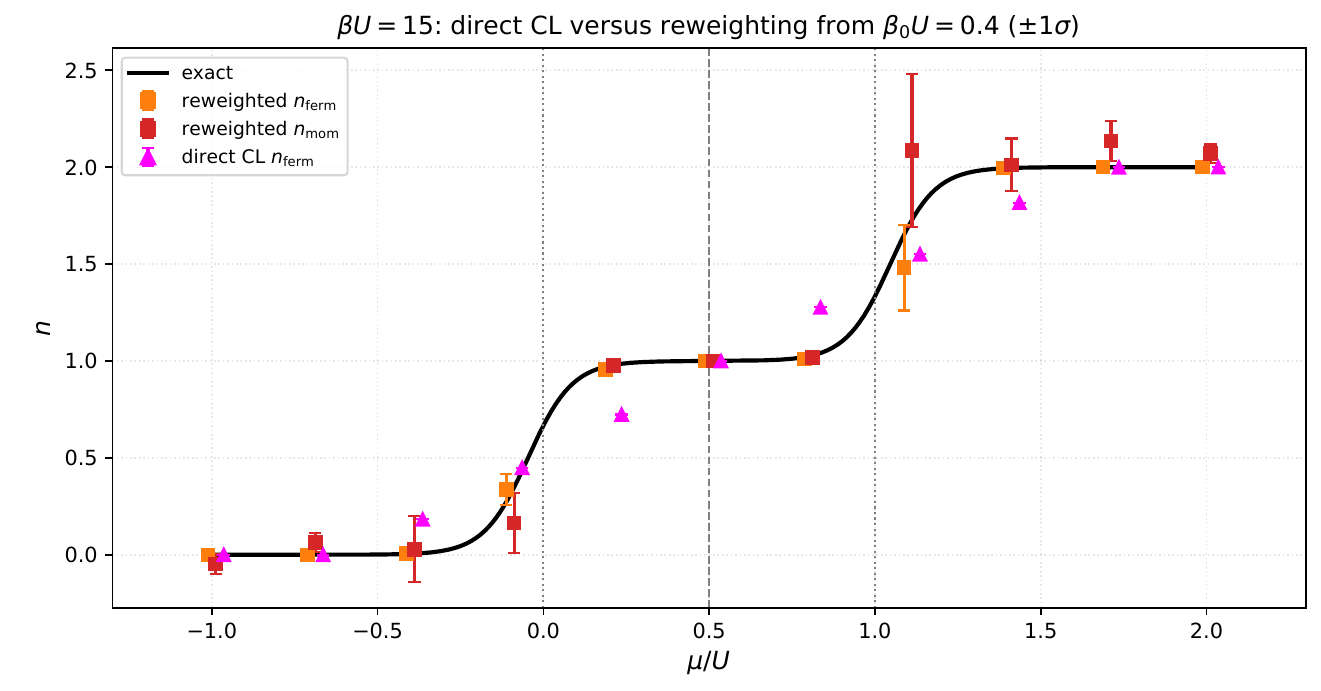}\hfill
\includegraphics[width=0.48\textwidth]
{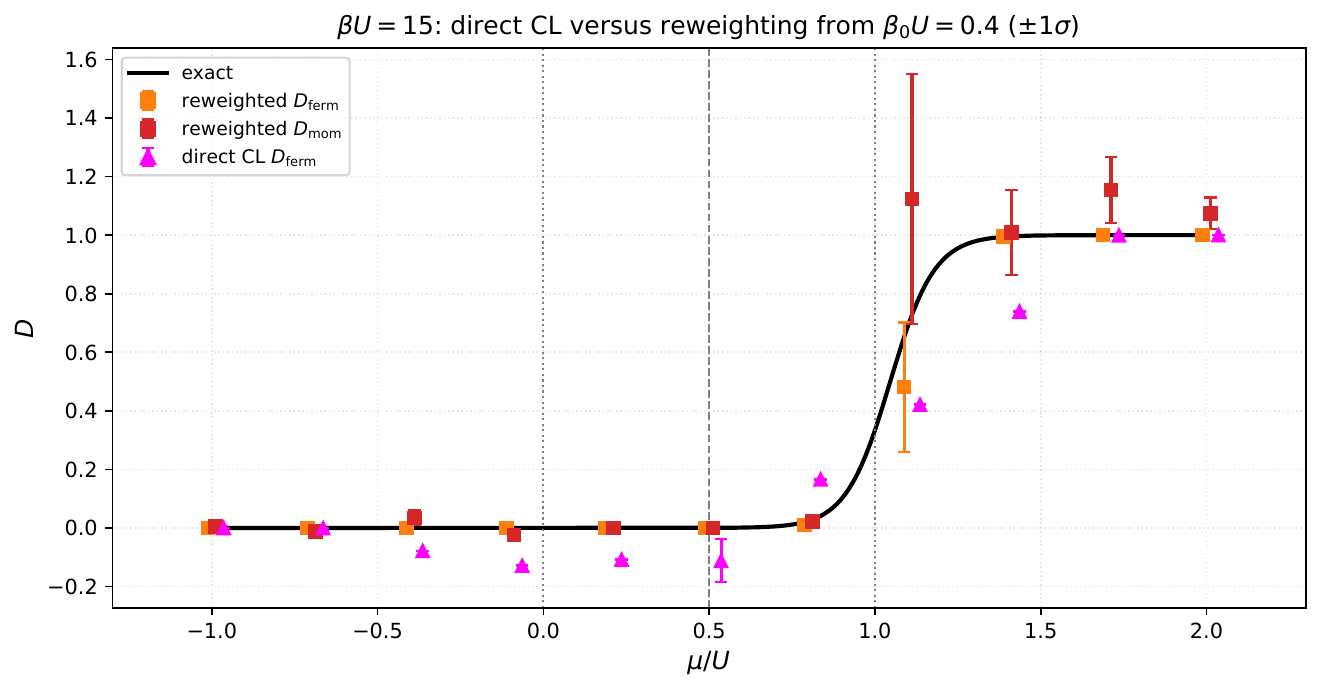}

\medskip

\includegraphics[width=0.48\textwidth]
{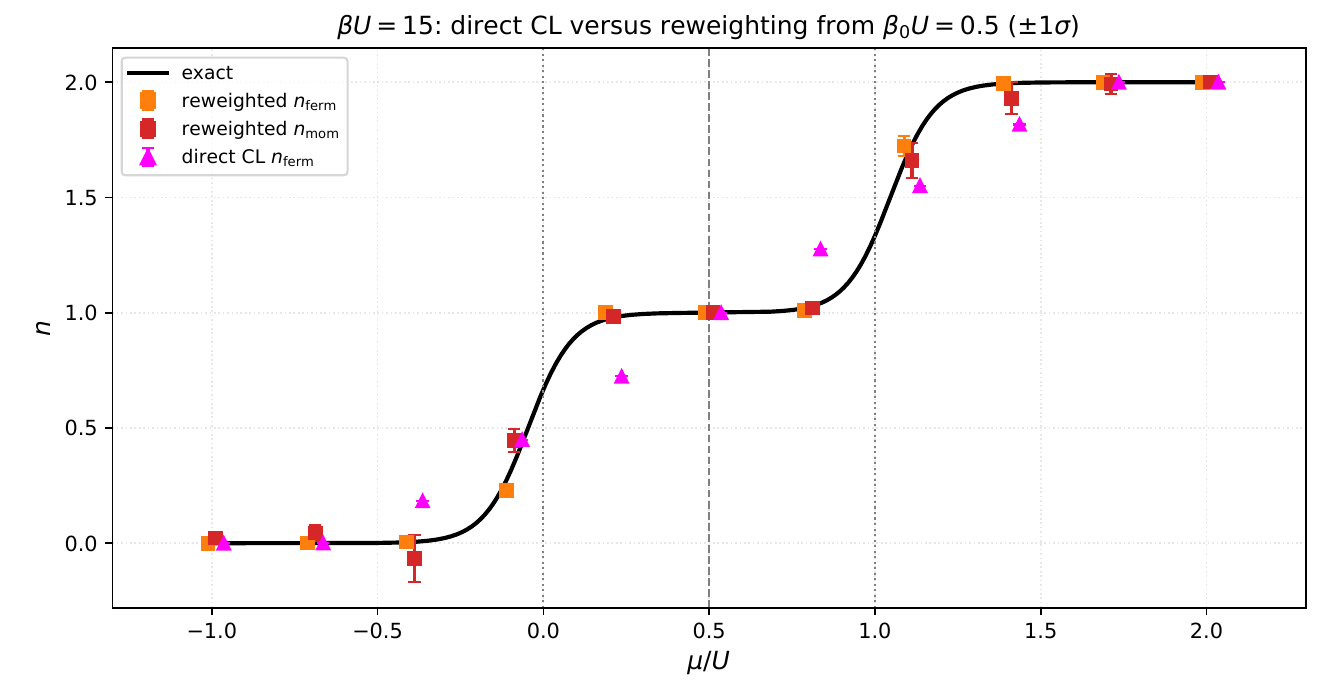}\hfill
\includegraphics[width=0.48\textwidth]
{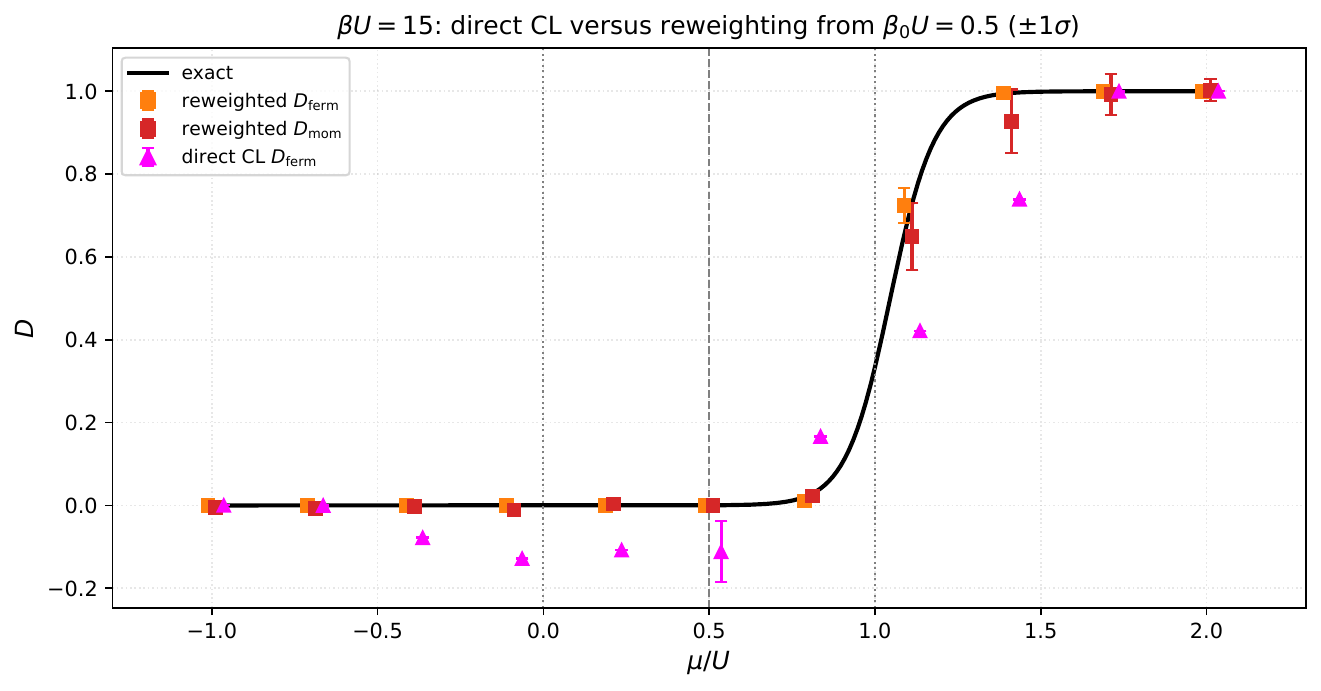}
\caption{Density (left) and double occupancy (right)
reweighted to $\beta U=15$ from $\beta_0 U=0.4$
(upper row) and $\beta_0 U=0.5$ (lower row).
Orange and red squares denote the
reweighted fermionic and moment estimates,
respectively. Magenta triangles show the fermionic
estimates obtained from direct CL at $\beta U=15$.
The black curves give the exact thermal averages.
The symbols are offset horizontally for clarity,
and the error bars represent one standard error.}
\label{fig:refdep}
\end{figure}

Figure~\ref{fig:refdep} compares the
reweighted estimates from both reference ensembles
with direct CL at the target temperature.
For both choices of $\beta_0$, reweighting resolves
the singly occupied plateau in the density, where
direct CL shows substantial discrepancies.
The improvement is also evident in double
occupancy. In particular, at $\mu/U=0.2$ and $0.8$,
the reweighted estimates lie close to the exact
curve, whereas direct CL underestimates double
occupancy at the former chemical potential and
overestimates it at the latter.

The main difference between the two
reference ensembles is the statistical precision
of the reweighted estimates. For each of the two
moment estimators, the statistical uncertainty
is smaller for $\beta_0 U=0.5$ at nine of the ten
chemical potentials away from half filling.
The difference is particularly pronounced near
the upper occupation step at $\mu/U=1.1$, where
the quoted uncertainties of all four estimates
decrease by about a factor of five. For example,
the uncertainty in the density obtained from
$\nmom$ decreases from $0.395$ to $0.076$.
At the same chemical potential, $\Real R_W$
changes from $0.59\pm0.25$ to $1.11\pm0.18$.
The larger relative uncertainty in the
normalization for $\beta_0 U=0.4$ warrants caution
in interpreting the magnitude of this reduction.

Smaller statistical uncertainties do
not necessarily imply closer agreement with the
exact results. At $\mu/U=-0.1$, for example, the
fermionic density estimate obtained from
$\beta_0 U=0.4$ lies closer to the exact value
despite its larger uncertainty. Overall, for the
same number of chains and Langevin updates,
$\beta_0 U=0.5$ generally gives more precise
estimates of both observables at this target
temperature.

\section{Discussion and conclusions}
\label{sec:discussion}

We investigated whether temperature reweighting can improve complex Langevin estimates of the density and double occupancy in the one-site repulsive Hubbard model.
The availability of exact thermal averages allows us to examine the accuracy of both direct and reweighted CL over a range of temperatures and chemical potentials. Temperature reweighting from $\beta_0 U=0.5$ reproduces the chemical-potential dependence of the density and double occupancy in the one-site repulsive Hubbard model at $\beta U=5$ and $10$ across the range studied.
At $\beta U=10$ it recovers the occupation plateaus missed by direct CL.
At lower temperatures, the improvement persists on the singly occupied plateau, while the precision degrades near the occupation steps.

The direct CL results illustrate why agreement
with the exact solution for a single observable can
give a misleading impression of the accuracy of the
simulation. At $\beta U=2$ and $\mu/U=-0.1$, the density
differs from its exact value by less than $2\%$,
whereas the fermion estimate of double occupancy is
negative, despite the positive exact value
(figure~\ref{fig:directD}). The drift distributions
at this temperature exhibit slowly decaying tails
at all chemical potentials examined, indicating
that the drift criterion is not satisfied.
As the temperature decreases further, the
discrepancies in the density also become pronounced.
The failure of direct CL to reproduce the occupation
plateaus is consistent with the semiclassical
description in which interference among complex
saddles is essential for recovering the occupation
steps \cite{Tanizaki:2015rda,Hayata:2015lzj}.

Guided by the measured drift distributions,
we chose $\beta_0 U=0.5$ as our reference temperature.
At this temperature, the distributions fall steeply
over the measured range at all chemical potentials
studied. We verified that both observables follow
their exact thermal curves. The two density
estimators have comparable statistical uncertainties,
whereas the fermionic estimator of double occupancy
generally gives smaller uncertainties than the moment
estimator. This difference is consistent with the
weaker sensitivity of the fermionic estimator to
fluctuations of $\Real z$ near the centre of the
sampled distribution. The absence of poles in the
moment estimator therefore does not necessarily
translate into greater statistical precision.

At $\beta U=10$, the improvement over
direct CL is evident in both observables.
The reweighted density resolves the two occupation
steps near $\mu=0$ and $\mu=U$, while double
occupancy remains small across the singly occupied
plateau and rises near the second step.
For both observables, the fermionic and moment
estimates follow the exact thermal curves over
the full range of chemical potentials studied.

At $\beta U=15$, reweighting improves
both the density and double occupancy on the singly
occupied plateau, although the two density estimates
begin to separate near the lower occupation step.
At this target temperature, we also examined the
dependence on the choice of reference. For equal
numbers of chains and Langevin updates, reweighting
from $\beta_0 U=0.5$ generally gives smaller
statistical uncertainties than reweighting from
$\beta_0 U=0.4$. The reduction in uncertainty,
however, does not always lead to closer agreement
with the exact results.

At our lowest target temperature,
$\beta U=20$, the improvement over direct CL
remains substantial on the singly occupied
plateau. At $\mu/U=0.2$ and $0.8$, reweighting
reduces the absolute density residual from about
$0.27$ to below $0.016$ for both estimators.
The estimates of double occupancy also move
closer to their exact values. Near the occupation
steps, however, strong phase cancellations make
the reweighting denominator difficult to determine
accurately. At $\mu/U=-0.4$, the large uncertainty
in the moment estimate of the density makes the
loss of precision apparent. At $\mu/U=-0.1$,
both density estimates deviate substantially from
the exact value despite their comparatively
small quoted uncertainties. These results
illustrate the statistical limitations of
temperature reweighting with the available
trajectories.

These observations have implications
for applications where exact thermal averages
are unavailable. The mean phase magnitude $\Phi$
quantifies the cancellations among the sampled
reweighting factors, while the uncertainty in
their mean indicates how precisely the denominator
is determined. When the denominator is sufficiently
well resolved, comparing equivalent estimators
provides an additional consistency check.
Agreement between the estimators alone, however,
cannot exclude a common systematic error.
The drift distributions and estimator comparisons
can be supplemented by thermodynamic consistency
checks based on the configurational temperature
\cite{Joseph:2025fcd,Joseph:2025xbn,
JosephKumarLattice2025}.

A natural extension of this work is
to study small Hubbard clusters with hopping.
Exact diagonalization would provide independent
benchmarks for examining how spatial correlations
and lattice size affect the range of temperatures
accessible from a single reference ensemble.
The computational cost may increase rapidly
with volume if the overlap between the reference
and target ensembles decreases exponentially.

The three-dimensional XY model at
finite chemical potential provides another
setting in which to investigate temperature
reweighting. Direct CL has been found to give
incorrect results in the disordered phase
\cite{AartsJamesLattice2010,Joseph:2025xbn}.
Reweighting from the ordered phase would allow
us to examine the limitations of the method
across a phase transition, where the overlap
may be small. Worldline simulations provide
independent benchmarks for the action and
number densities.

In two-dimensional strong-coupling QCD,
Bloch investigated CL reweighting in the quark
mass and chemical potential
\cite{Bloch:2017ods,Bloch:2017sfg}.
In finite-density lattice QCD, comparisons with
multiparameter reweighting \cite{Fodor:2001au}
showed agreement with direct CL at weak gauge
coupling and a breakdown of CL on coarser
lattices \cite{Fodor:2015doa}. These results
motivate investigating whether temperature
reweighting of high-temperature CL ensembles
can extend the calculation towards the QCD
transition.

\section*{Code and data availability} 
\addcontentsline{toc}{section}{Code and data availability} 

The Python code for complex Langevin simulations, together with the exact benchmarks, numerical
diagnostics, simulation parameters and random seeds,
is publicly available on
\href{https://github.com/akashsingh-physicist/complex-langevin-hubbard}{GitHub}.

\acknowledgments 

A.J. thanks the Mandelstam Institute for Theoretical Physics (MITP) and the National Institute for Theoretical and Computational Sciences (NITheCS) for support. The work of A.K. was partly supported by the Deutsche Forschungsgemeinschaft (DFG, German Research Foundation) through the Collaborative Research Center TRR 211 ``Strong-interaction matter under extreme conditions'' -- project number 315477589, and by the National Natural Science Foundation of China under Grant Nos. 12293064, 12293060, and 12325508, as well as by the National Key R\&D Program of China under Contract No. 2022YFA1604900. A.S. acknowledges support for this work from the South African Research Chairs Initiative of the Department of Science, Technology, and Innovation (DSTI) and the National Research Foundation (NRF), grant SARC20110101-078554. 

\appendix 

\section{Half filling and statistical analysis} 
\label{app:deriv} 

\subsection{Half filling} 
\label{app:half} 

At $\mu = U / 2$, the line $z = x + \ii U$ is invariant under continuous Langevin evolution with real noise. 
On this line $v(z) = \ii x$, and the weight~\eqref{eq:integrand} becomes 
\begin{equation} 
e^{- S_\beta(x + \ii U)} = 4 e^{\beta U / 2} e^{- \beta x^2 / (2 U)} \cos^2(\beta x/2). 
\label{eq:halfweight} 
\end{equation} 
The original contour can be shifted to this line, where the weight is real and nonnegative. 
The zeros at $x_\ell = (2 \ell + 1) \pi / \beta$ divide the line into intervals. 
Near a zero, the drift behaves as $2 / (x - x_\ell)$ and pushes the field away from the zero on either side, so a continuous trajectory that starts in one interval remains there \cite{RevuzYor1999, Aarts:2017vrv}. 
The exact contour average combines all intervals with the weights \eqref{eq:halfweight}. 
In a simulation with finite steps, the relative populations can depend on how the trajectories were initialized and on whether an update crosses a zero. 
Substituting $z = x + \ii U$ in eqs. \eqref{eq:fermobs} and \eqref{eq:sd} gives $\Real \nferm = \Real \nmom = 1$ away from the poles. 
The real part of the density is therefore independent of the distribution of $x$ on this line. 
For double occupancy, $\Real \Dmom = 1 / (2 \beta U) - x^2 / (2 U^2)$, so its average depends on how the intervals between zeros are populated. 

The determinant zeros also affect the error estimates. 
Close to a zero $x_\ell$ the weight vanishes as $(x - x_\ell)^2$, while $\Dferm$ grows in magnitude as $|x - x_\ell|^{-2}$. 
The weight keeps the first moment locally finite, but squaring the estimator introduces an integrand proportional to $|x - x_\ell|^{-2}$, yielding a divergent second moment. 
The moment estimator $\Dmom$ stays finite at the zeros. 
On the invariant line, eq. \eqref{eq:Wpole} reduces to 
\begin{equation} 
W(x + \ii U) = e^{(\beta - \beta_0) U / 2} e^{- (\beta - \beta_0) x^2 / (2 U)}
\frac{\cos^2(\beta x / 2)}{\cos^2(\beta_0 x / 2)}. 
\label{eq:halfW} 
\end{equation} 
At a reference zero $x_\ell^{(0)} = (2 \ell + 1) \pi / \beta_0$, the factor $\cos^2(\beta x_\ell^{(0)} / 2)$ equals unity for $\beta / \beta_0 = 10, 20, 30, 40$, the four ratios used at $\beta_0 U = 0.5$. 
For reweighting from $\beta_0 U = 0.4$ to $\beta U = 15$, $\beta / \beta_0 = 37.5$ and this factor equals $1 / 2$. 
In each case $W$ diverges as $|x - x_\ell^{(0)}|^{-2}$. 
Since the reference weight vanishes quadratically, the second moment of $W$ diverges under the exact reference measure on this line. 
The quoted errors of the reweighted double occupancy at half filling therefore require caution for both reference temperatures. 

\subsection{Statistical analysis} 
\label{app:stat} 

Since successive measurements along a Langevin trajectory are correlated, we treat each independent chain as a single bin and estimate the statistical uncertainties using the delete-one-chain jackknife \cite{Efron:1979bxm, FlyvbjergPetersen1989, Wolff:2003sm}. 
For an ensemble of $G$ chains, we define 
\begin{equation} 
A_j = \sum_{k \in j} \omega_k O(z_k), \qquad 
B_j = \sum_{k \in j} \omega_k, \qquad 
\widehat R = \frac{\sum_j A_j}{\sum_j B_j}. 
\label{eq:blockratio} 
\end{equation} 
Here $\omega_k = \epsilon_k$ for direct CL and $\omega_k = \epsilon_k W(z_k)$ for reweighting, with the observable evaluated at the target temperature in the latter case. 
Omitting chain $j$ from both the numerator and denominator, we obtain 
\begin{equation} 
R_{(-j)} = \frac{\sum_{j' \ne j} A_{j'}}{\sum_{j' \ne j} B_{j'}}, \qquad 
\overline R_{(-)} = \frac{1}{G} \sum_j R_{(-j)}.
\label{eq:leaveoneout}
\end{equation} 
We estimate the variance of the real part of the ratio by
\begin{equation} 
\widehat{\operatorname{Var}}(\Real\widehat R) = \frac{G - 1}{G} \sum_j \left(\Real R_{(-j)} - \Real \overline R_{(-)}\right)^2. 
\label{eq:jackvariance} 
\end{equation} 

The same procedure applies to the imaginary part. 
For the difference between two estimators evaluated on the same trajectories, we omit the same chain from both estimates to preserve their correlation. 
When the denominator is poorly determined, the leave-one-chain-out ratios can cluster around an inaccurate central value.
In that case eq.~\eqref{eq:jackvariance} need not describe the scatter across independent ensembles.
\section{Supplementary figures and numerical checks} 
\label{app:supplement} 

\subsection{Thermalization and step-size dependence} 
\label{app:settings} 

\begin{figure}[htbp] 
\centering 
\includegraphics[width=\textwidth]{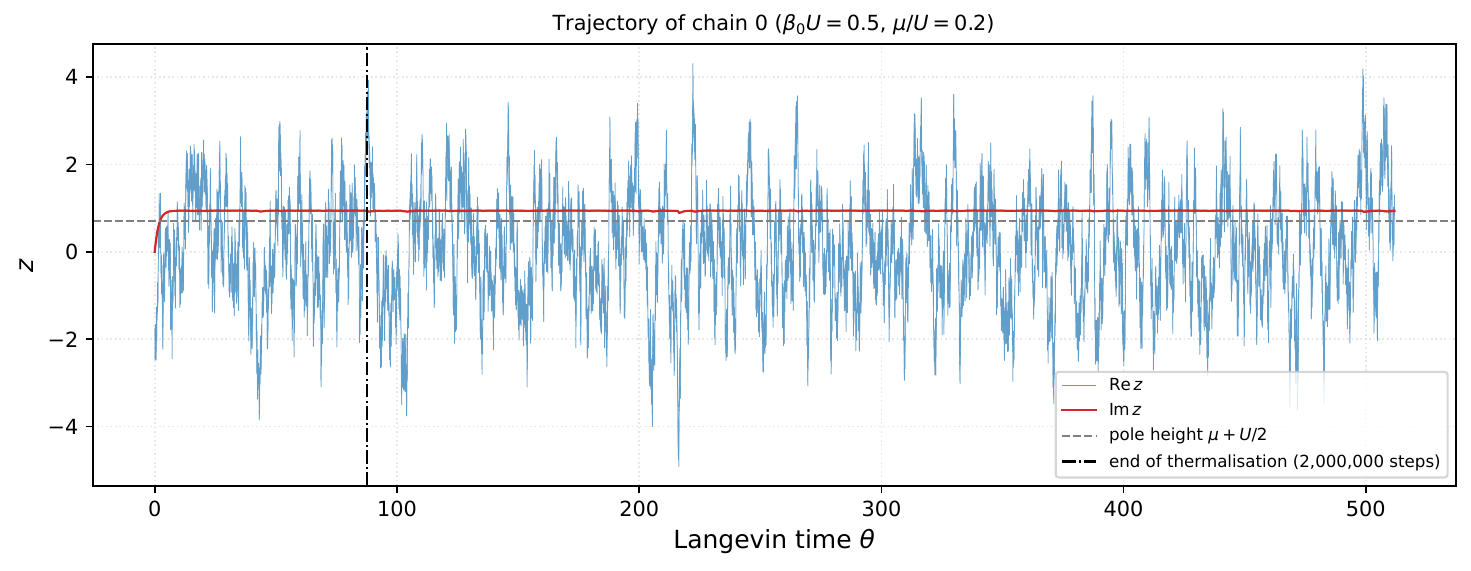} 
\caption{Real and imaginary parts of one chain at $\beta_0 U = 0.5$ and $\mu / U = 0.2$, started at $\Imag z = 0$. 
The horizontal guide marks the height of the pole line, $\Imag z = \mu + U / 2$, and the vertical guide marks the end of the thermalization phase.} 
\label{fig:traj} 
\end{figure}

In the reference trajectory shown in figure \ref{fig:traj} at $\mu / U = 0.2$, $\Imag z$ rises from zero and settles above the pole line well before the end of thermalization. 
During production, $\Real z$ fluctuates about zero and $\Imag z$ shows no visible drift. 
The discarded interval thus covers the initial relaxation of $\Imag z$ in this chain. 

Near a drift pole, both the drift displacement $\epsilon_n |K_\beta(z_n)|$ and the noise scale $\sqrt{2 \epsilon_n}$ affect the resolution of the trajectory
\cite{KloedenPlaten1992, Mandl:2026ebc}. 
At $\beta_0 U = 0.5$ and the four values of $\mu / U$ $- 0.1$, $0.2$, $0.8$, $1.1$, we used the same Euler--Maruyama update with either a fixed or an adaptive
step. 
We halved the fixed step or the adaptive step cap and doubled the number of thermalization and production updates, recording a measurement every 200 updates. 

\begin{figure}[htbp] 
\centering 
\includegraphics[width=\textwidth]{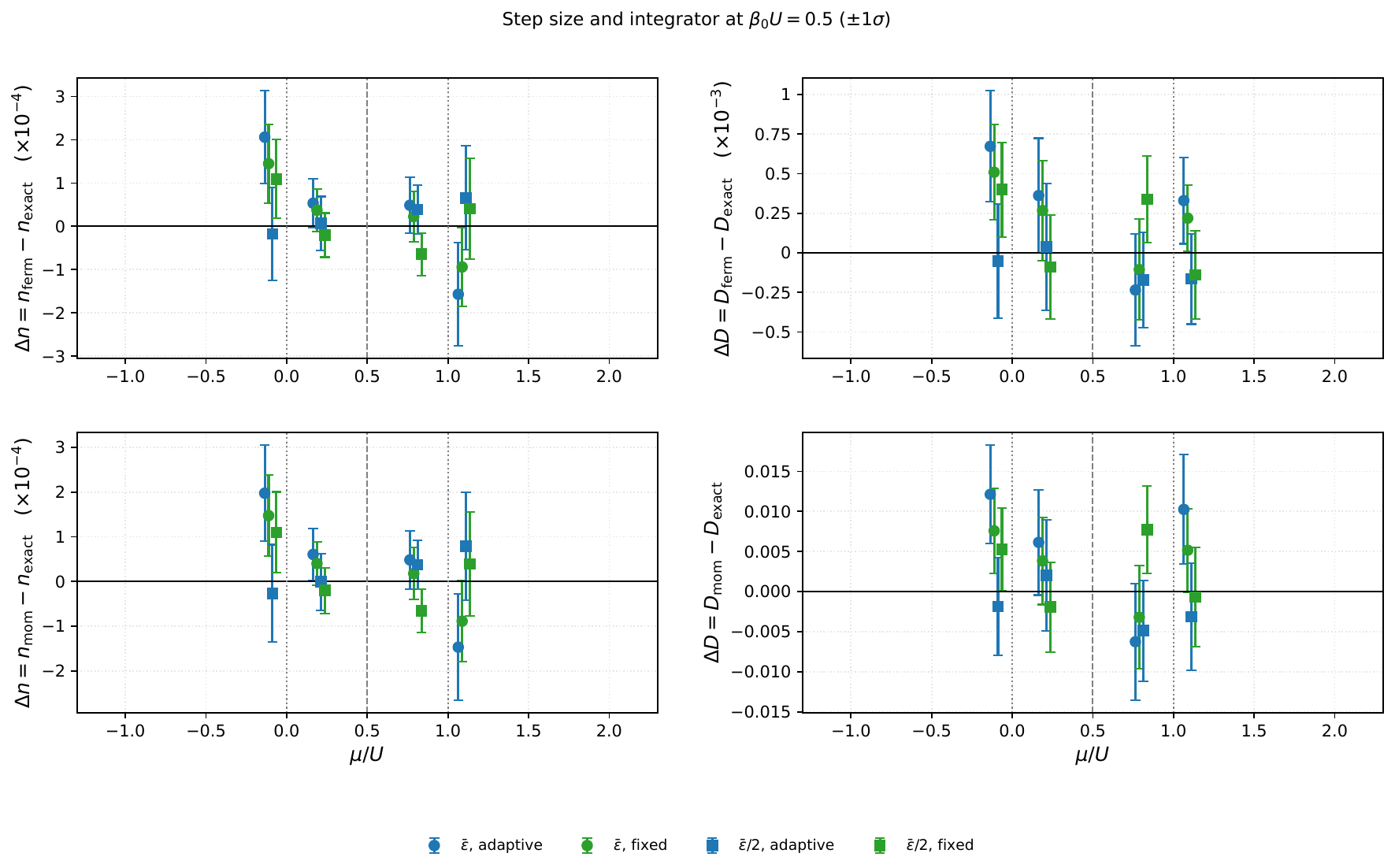} 
\caption{Step-size dependence at $\beta_0 U = 0.5$. 
The panels show the signed residuals of $\nferm$ and $\Dferm$ (upper row) and $\nmom$ and $\Dmom$ (lower row) for adaptive and fixed steps at $\bar\epsilon = 5 \times10^{-5}$ and $\bar\epsilon/2$.} 
\label{fig:stepsize} 
\end{figure}

Figure \ref{fig:stepsize} shows that halving the fixed step or the adaptive step cap changes the estimates of the density and double occupancy by at most about 1.6 combined standard errors. 
The differences between fixed and adaptive steps are also within about $1.5$ combined standard errors. 
These comparisons support the use of $\bar\epsilon = 5 \times 10^ {- 5} $ for both reference observables across the four chemical potentials tested, within the statistical precision of our simulations. 

\subsection{Residuals of the reweighted estimates} 
\label{app:refplots} 

\begin{figure}[htbp] 
\centering 
\includegraphics[width=\textwidth,height=0.40\textheight,keepaspectratio]{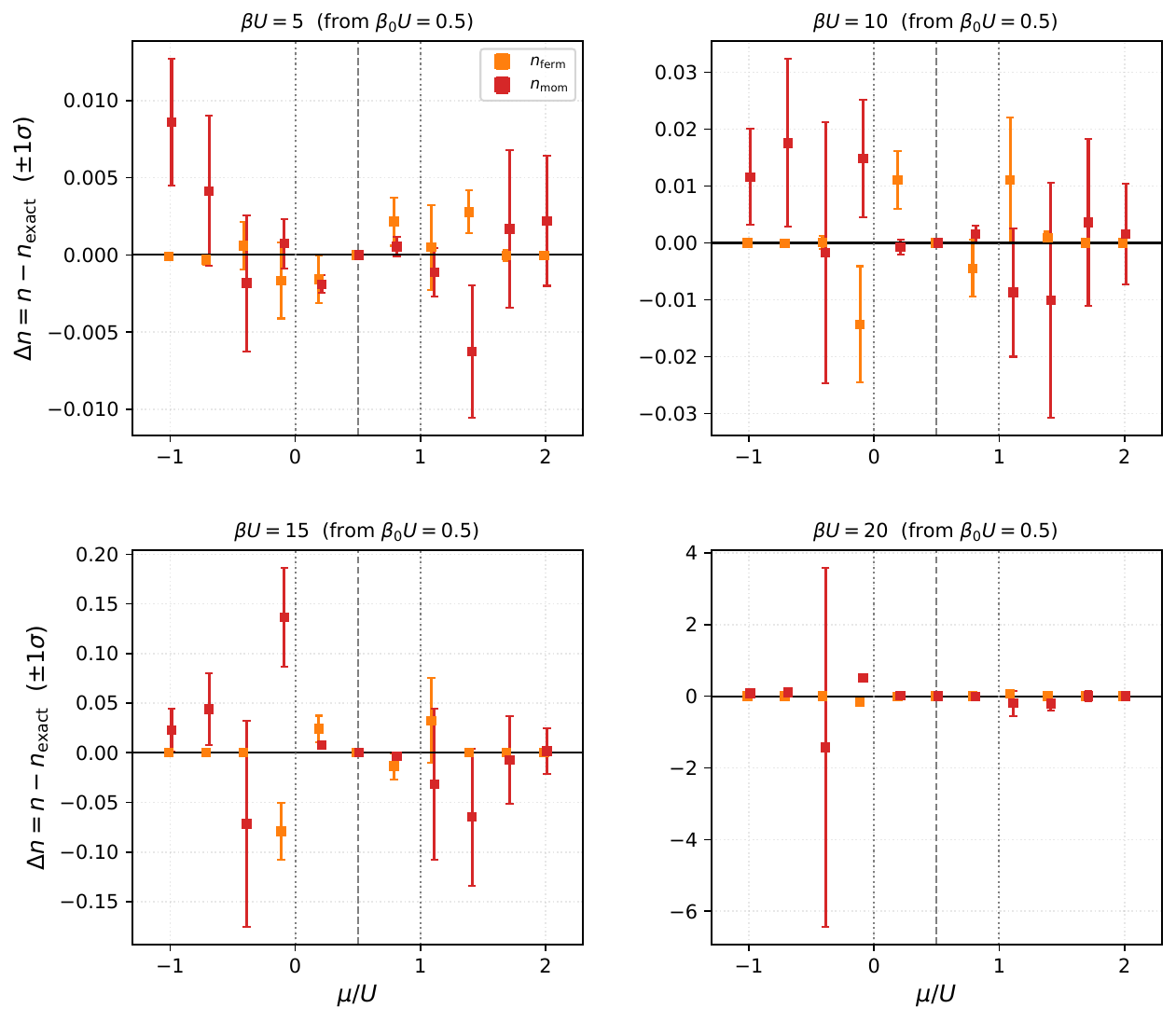} 
\par\smallskip 
\includegraphics[width=\textwidth,height=0.40\textheight,keepaspectratio]{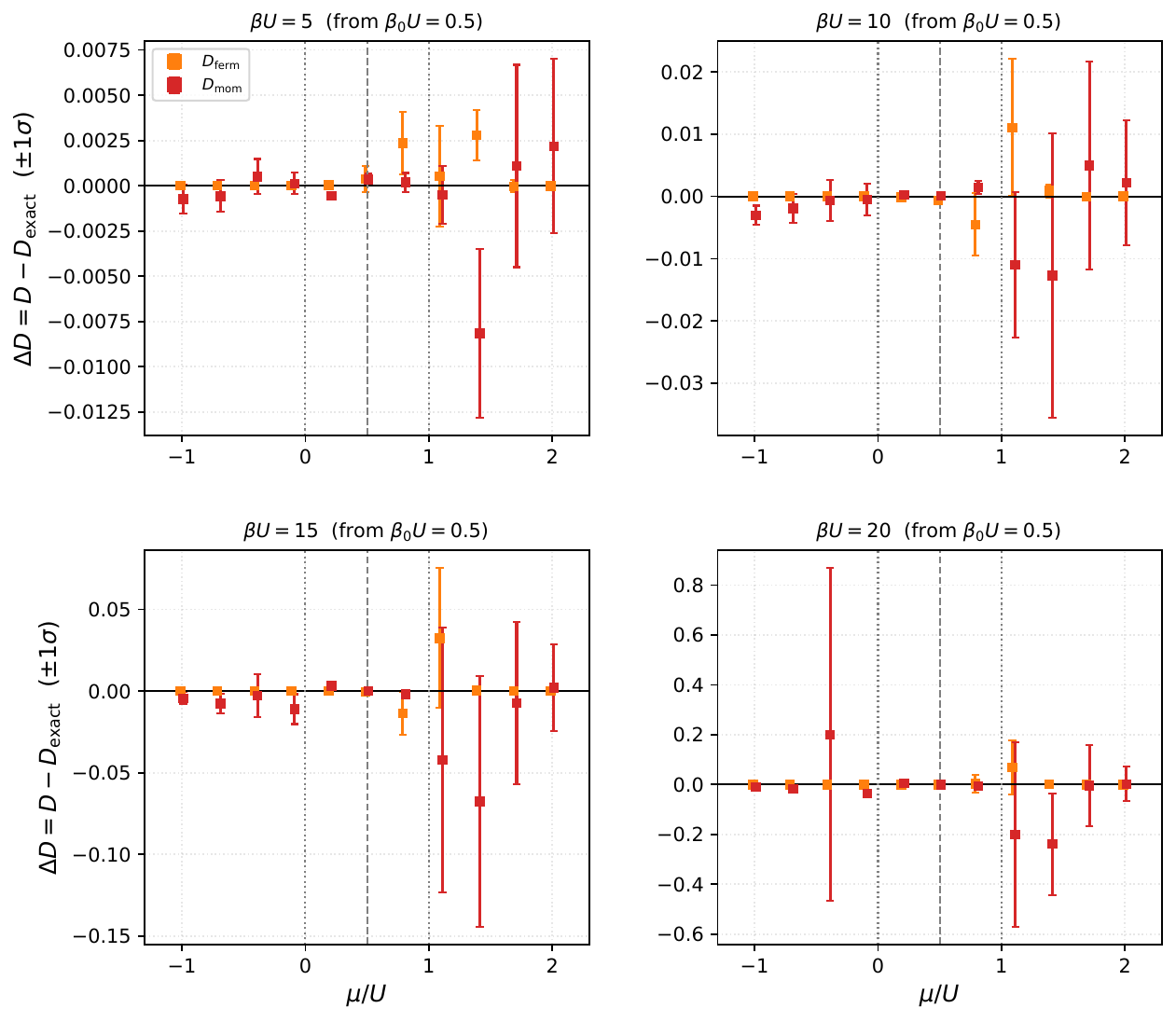} 
\caption{Signed residuals of the density (upper panels) and double occupancy (lower panels) reweighted from $\beta_0 U = 0.5$, for the targets of figure \ref{fig:rwgrid}.
The symbols follow figures~\ref{fig:rwgrid} and~\ref{fig:rwgridD}.
Each panel uses its own vertical scale to display the full error bars.}
\label{fig:rwres} 
\end{figure}

The upper panels of figure \ref{fig:rwres} show the density residuals after reweighting from $\beta_0 U = 0.5$. 
At $\beta U = 5$ and $10$, the residuals are small across the range of chemical potentials studied. 
At $\beta U = 15$ and $20$, both estimates remain close to the exact density on the singly occupied plateau. 
At $\mu / U = - 0.1$, however, the fermionic estimate falls below the exact density and the moment estimate lies above it. 
For double occupancy (lower panels), the fermionic residual remains close to zero at $\mu / U = - 0.1$ even at $\beta U = 20$, where the density residual is substantial. 
Near the second occupation step, at $\mu / U = 1.1$, the uncertainties in both estimates of double occupancy increase as the temperature decreases. 
The loss of precision thus depends on both the observable and the chemical potential. 

\subsection{Comparison of the reweighted density estimators} 
\label{app:rwpair} 

\begin{figure}[htbp] 
\centering 
\includegraphics[width=\textwidth]{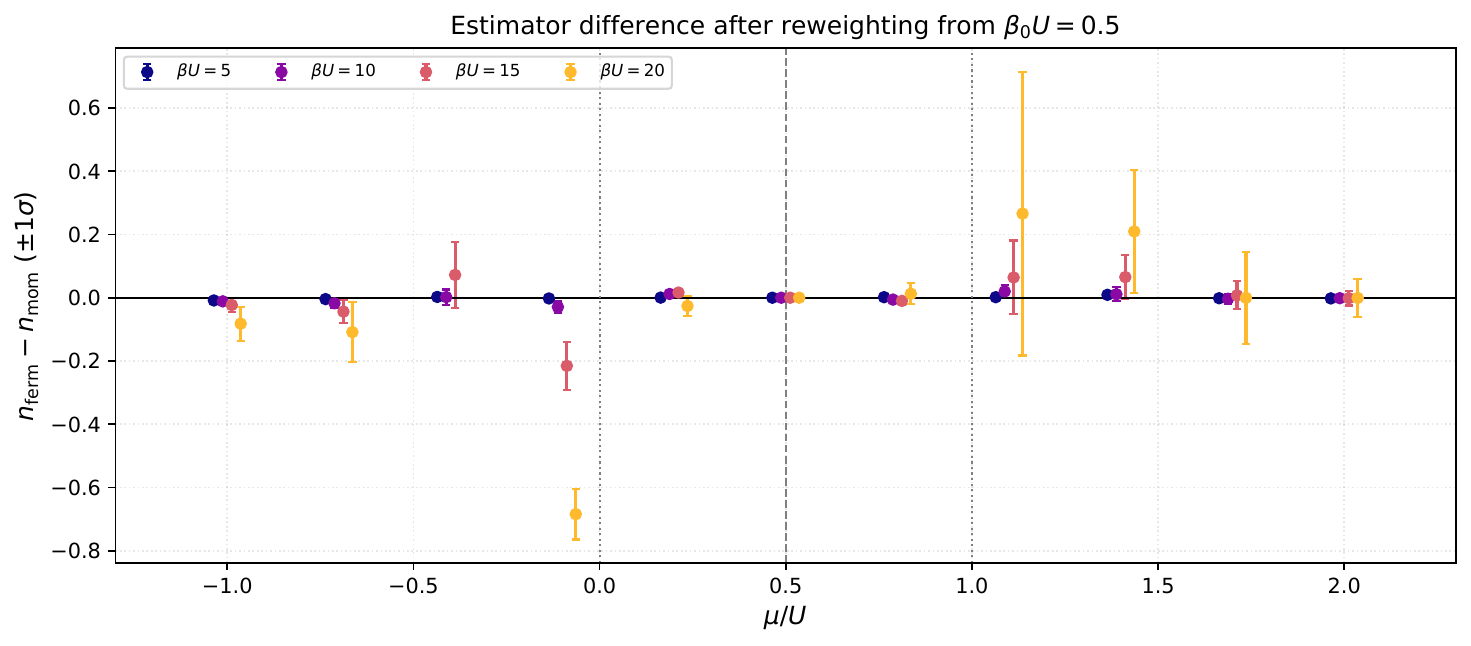} 
\caption{Real part of the difference between the fermionic and moment density estimates in eq. \eqref{eq:rwdensitydiff} after reweighting from $\beta_0 U = 0.5$ to the four target temperatures. 
The panel expands the region around zero, omitting only the point at $\beta U=20$ and $\mu/U=-0.4$.
The symbols are offset horizontally for clarity.}
\label{fig:rwpaired} 
\end{figure}

At $\beta U=20$ the real part of the paired density difference is $1.43\pm5.00$ at $\mu/U=-0.4$ and $-0.684\pm0.080$ at $\mu/U=-0.1$ (figure~\ref{fig:rwpaired}).
Both differences contain the same denominator as the individual ratios at the corresponding chemical potential.
The smaller quoted error at $\mu/U=-0.1$ therefore cannot be used to assign a statistical significance to the separation of the estimates.

\bibliographystyle{JHEP} 
\bibliography{references} 

\providecommand{\href}[2]{#2}\begingroup\raggedright\begin{thebibliography}{10}

\bibitem{Loh:1990zz}
E.~Y. Loh, J.~E. Gubernatis, R.~T. Scalettar, S.~R. White, D.~J. Scalapino and
  R.~L. Sugar, \emph{{Sign problem in the numerical simulation of many-electron
  systems}}, \href{http://dx.doi.org/10.1103/PhysRevB.41.9301}{\emph{Phys. Rev.
  B} {\bfseries 41} (1990) 9301--9307}.

\bibitem{deForcrand:2009zkb}
P.~de~Forcrand, \emph{{Simulating QCD at finite density}},
  \href{http://dx.doi.org/10.22323/1.091.0010}{\emph{PoS} {\bfseries LAT2009}
  (2009) 010}, [\href{https://arxiv.org/abs/1005.0539}{{\ttfamily 1005.0539}}].

\bibitem{Nagata:2021ugx}
K.~Nagata, \emph{{Finite-density lattice QCD and sign problem: Current status
  and open problems}},
  \href{http://dx.doi.org/10.1016/j.ppnp.2022.103991}{\emph{Prog. Part. Nucl.
  Phys.} {\bfseries 127} (2022) 103991},
  [\href{https://arxiv.org/abs/2108.12423}{{\ttfamily 2108.12423}}].

\bibitem{Troyer:2004ge}
M.~Troyer and U.-J. Wiese, \emph{{Computational complexity and fundamental
  limitations to fermionic quantum Monte Carlo simulations}},
  \href{http://dx.doi.org/10.1103/PhysRevLett.94.170201}{\emph{Phys. Rev.
  Lett.} {\bfseries 94} (2005) 170201},
  [\href{https://arxiv.org/abs/cond-mat/0408370}{{\ttfamily
  cond-mat/0408370}}].

\bibitem{Gattringer:2016kco}
C.~Gattringer and K.~Langfeld, \emph{{Approaches to the sign problem in lattice
  field theory}}, \href{http://dx.doi.org/10.1142/S0217751X16430077}{\emph{Int.
  J. Mod. Phys. A} {\bfseries 31} (2016) 1643007},
  [\href{https://arxiv.org/abs/1603.09517}{{\ttfamily 1603.09517}}].

\bibitem{Berger:2019odf}
C.~E. Berger, L.~Rammelm{\"u}ller, A.~C. Loheac, F.~Ehmann, J.~Braun and J.~E.
  Drut, \emph{{Complex Langevin and other approaches to the sign problem in
  quantum many-body physics}},
  \href{http://dx.doi.org/10.1016/j.physrep.2020.09.002}{\emph{Phys. Rept.}
  {\bfseries 892} (2021) 1--54},
  [\href{https://arxiv.org/abs/1907.10183}{{\ttfamily 1907.10183}}].

\bibitem{Aarts:2026uiu}
G.~Aarts and D.~Sexty, \emph{{Lattice field theories with a sign problem}},
  \href{https://arxiv.org/abs/2604.24290}{{\ttfamily 2604.24290}}.

\bibitem{Parisi:1980ys}
G.~Parisi and Y.-s. Wu, \emph{{Perturbation Theory Without Gauge Fixing}},
  {\emph{Sci. Sin.} {\bfseries 24} (1981) 483}.

\bibitem{Damgaard:1987rr}
P.~H. Damgaard and H.~Huffel, \emph{{Stochastic Quantization}},
  \href{http://dx.doi.org/10.1016/0370-1573(87)90144-X}{\emph{Phys. Rept.}
  {\bfseries 152} (1987) 227}.

\bibitem{Parisi:1983mgm}
G.~Parisi, \emph{{ON COMPLEX PROBABILITIES}},
  \href{http://dx.doi.org/10.1016/0370-2693(83)90525-7}{\emph{Phys. Lett. B}
  {\bfseries 131} (1983) 393--395}.

\bibitem{Klauder:1983sp}
J.~R. Klauder, \emph{{Coherent State Langevin Equations for Canonical Quantum
  Systems With Applications to the Quantized Hall Effect}},
  \href{http://dx.doi.org/10.1103/PhysRevA.29.2036}{\emph{Phys. Rev. A}
  {\bfseries 29} (1984) 2036--2047}.

\bibitem{Aarts:2008wh}
G.~Aarts, \emph{{Can stochastic quantization evade the sign problem? The
  relativistic Bose gas at finite chemical potential}},
  \href{http://dx.doi.org/10.1103/PhysRevLett.102.131601}{\emph{Phys. Rev.
  Lett.} {\bfseries 102} (2009) 131601},
  [\href{https://arxiv.org/abs/0810.2089}{{\ttfamily 0810.2089}}].

\bibitem{Sexty:2013ica}
D.~Sexty, \emph{{Simulating full QCD at nonzero density using the complex
  Langevin equation}},
  \href{http://dx.doi.org/10.1016/j.physletb.2014.01.019}{\emph{Phys. Lett. B}
  {\bfseries 729} (2014) 108--111},
  [\href{https://arxiv.org/abs/1307.7748}{{\ttfamily 1307.7748}}].

\bibitem{Aarts:2014bwa}
G.~Aarts, E.~Seiler, D.~Sexty and I.-O. Stamatescu, \emph{{Simulating QCD at
  nonzero baryon density to all orders in the hopping parameter expansion}},
  \href{http://dx.doi.org/10.1103/PhysRevD.90.114505}{\emph{Phys. Rev. D}
  {\bfseries 90} (2014) 114505},
  [\href{https://arxiv.org/abs/1408.3770}{{\ttfamily 1408.3770}}].

\bibitem{Joseph:2019sof}
A.~Joseph and A.~Kumar, \emph{{Complex Langevin Simulations of Zero-dimensional
  Supersymmetric Quantum Field Theories}},
  \href{http://dx.doi.org/10.1103/PhysRevD.100.074507}{\emph{Phys. Rev. D}
  {\bfseries 100} (2019) 074507},
  [\href{https://arxiv.org/abs/1908.04153}{{\ttfamily 1908.04153}}].

\bibitem{Joseph:2020gdh}
A.~Joseph and A.~Kumar, \emph{{Complex Langevin dynamics and supersymmetric
  quantum mechanics}},
  \href{http://dx.doi.org/10.1007/JHEP10(2021)186}{\emph{JHEP} {\bfseries 10}
  (2021) 186}, [\href{https://arxiv.org/abs/2011.08107}{{\ttfamily
  2011.08107}}].

\bibitem{Aarts:2009uq}
G.~Aarts, E.~Seiler and I.-O. Stamatescu, \emph{{The Complex Langevin method:
  When can it be trusted?}},
  \href{http://dx.doi.org/10.1103/PhysRevD.81.054508}{\emph{Phys. Rev. D}
  {\bfseries 81} (2010) 054508},
  [\href{https://arxiv.org/abs/0912.3360}{{\ttfamily 0912.3360}}].

\bibitem{Aarts:2011ax}
G.~Aarts, F.~A. James, E.~Seiler and I.-O. Stamatescu, \emph{{Complex Langevin:
  Etiology and Diagnostics of its Main Problem}},
  \href{http://dx.doi.org/10.1140/epjc/s10052-011-1756-5}{\emph{Eur. Phys. J.
  C} {\bfseries 71} (2011) 1756},
  [\href{https://arxiv.org/abs/1101.3270}{{\ttfamily 1101.3270}}].

\bibitem{Scherzer:2018hid}
M.~Scherzer, E.~Seiler, D.~Sexty and I.-O. Stamatescu, \emph{{Complex Langevin
  and boundary terms}},
  \href{http://dx.doi.org/10.1103/PhysRevD.99.014512}{\emph{Phys. Rev. D}
  {\bfseries 99} (2019) 014512},
  [\href{https://arxiv.org/abs/1808.05187}{{\ttfamily 1808.05187}}].

\bibitem{Scherzer:2019lrh}
M.~Scherzer, E.~Seiler, D.~Sexty and I.~O. Stamatescu, \emph{{Controlling
  Complex Langevin simulations of lattice models by boundary term analysis}},
  \href{http://dx.doi.org/10.1103/PhysRevD.101.014501}{\emph{Phys. Rev. D}
  {\bfseries 101} (2020) 014501},
  [\href{https://arxiv.org/abs/1910.09427}{{\ttfamily 1910.09427}}].

\bibitem{Seiler:2020mkh}
E.~Seiler, \emph{{Complex Langevin: Boundary terms at poles}},
  \href{http://dx.doi.org/10.1103/PhysRevD.102.094507}{\emph{Phys. Rev. D}
  {\bfseries 102} (2020) 094507},
  [\href{https://arxiv.org/abs/2006.04714}{{\ttfamily 2006.04714}}].

\bibitem{Aarts:2017vrv}
G.~Aarts, E.~Seiler, D.~Sexty and I.-O. Stamatescu, \emph{{Complex Langevin
  dynamics and zeroes of the fermion determinant}},
  \href{http://dx.doi.org/10.1007/JHEP05(2017)044}{\emph{JHEP} {\bfseries 05}
  (2017) 044}, [\href{https://arxiv.org/abs/1701.02322}{{\ttfamily
  1701.02322}}].

\bibitem{Mollgaard:2013qra}
A.~Mollgaard and K.~Splittorff, \emph{{Complex Langevin Dynamics for chiral
  Random Matrix Theory}},
  \href{http://dx.doi.org/10.1103/PhysRevD.88.116007}{\emph{Phys. Rev. D}
  {\bfseries 88} (2013) 116007},
  [\href{https://arxiv.org/abs/1309.4335}{{\ttfamily 1309.4335}}].

\bibitem{Nishimura:2015pba}
J.~Nishimura and S.~Shimasaki, \emph{{New Insights into the Problem with a
  Singular Drift Term in the Complex Langevin Method}},
  \href{http://dx.doi.org/10.1103/PhysRevD.92.011501}{\emph{Phys. Rev. D}
  {\bfseries 92} (2015) 011501},
  [\href{https://arxiv.org/abs/1504.08359}{{\ttfamily 1504.08359}}].

\bibitem{Nagata:2016vkn}
K.~Nagata, J.~Nishimura and S.~Shimasaki, \emph{{Argument for justification of
  the complex Langevin method and the condition for correct convergence}},
  \href{http://dx.doi.org/10.1103/PhysRevD.94.114515}{\emph{Phys. Rev. D}
  {\bfseries 94} (2016) 114515},
  [\href{https://arxiv.org/abs/1606.07627}{{\ttfamily 1606.07627}}].

\bibitem{Nagata:2018net}
K.~Nagata, J.~Nishimura and S.~Shimasaki, \emph{{Testing the criterion for
  correct convergence in the complex Langevin method}},
  \href{http://dx.doi.org/10.1007/JHEP05(2018)004}{\emph{JHEP} {\bfseries 05}
  (2018) 004}, [\href{https://arxiv.org/abs/1802.01876}{{\ttfamily
  1802.01876}}].

\bibitem{Salcedo:2018fvt}
L.~L. Salcedo and E.~Seiler, \emph{{Schwinger{\textendash}Dyson equations and
  line integrals}}, \href{http://dx.doi.org/10.1088/1751-8121/aaefca}{\emph{J.
  Phys. A} {\bfseries 52} (2019) 035201},
  [\href{https://arxiv.org/abs/1809.06888}{{\ttfamily 1809.06888}}].

\bibitem{Mandl:2025mav}
M.~Mandl, E.~Seiler and D.~Sexty, \emph{{Necessary and sufficient conditions
  for correctness of complex Langevin}},
  \href{http://dx.doi.org/10.1088/1751-8121/ae2245}{\emph{J. Phys. A}
  {\bfseries 58} (2025) 495202},
  [\href{https://arxiv.org/abs/2508.14512}{{\ttfamily 2508.14512}}].

\bibitem{Joseph:2025fcd}
A.~Joseph and A.~Kumar, \emph{{Thermodynamic diagnostics for complex Langevin
  simulations: the role of configurational temperature}},
  \href{http://dx.doi.org/10.1007/JHEP06(2026)198}{\emph{JHEP} {\bfseries 06}
  (2026) 198}, [\href{https://arxiv.org/abs/2509.08287}{{\ttfamily
  2509.08287}}].

\bibitem{Joseph:2025xbn}
A.~Joseph and A.~Kumar, \emph{{Configurational Temperature as a Diagnostic for
  Complex Langevin Dynamics in the 3D XY Model}},
  \href{https://arxiv.org/abs/2509.13314}{{\ttfamily 2509.13314}}.

\bibitem{JosephKumarLattice2025}
A.~Joseph and A.~Kumar, \emph{{Thermodynamic Consistency as a Reliability Test
  for Complex Langevin Simulations}},
  \href{http://dx.doi.org/10.22323/1.518.0269}{\emph{PoS} {\bfseries
  LATTICE2025} (2026) 269}, [\href{https://arxiv.org/abs/2601.20527}{{\ttfamily
  2601.20527}}].

\bibitem{Mandl:2026ebc}
M.~Mandl, \emph{{Correctness criteria for complex Langevin}},
  \href{http://dx.doi.org/10.1007/JHEP08(2026)110}{\emph{JHEP} {\bfseries 08}
  (2026) 110}, [\href{https://arxiv.org/abs/2604.12388}{{\ttfamily
  2604.12388}}].

\bibitem{Hubbard1963}
J.~Hubbard, \emph{{Electron correlations in narrow energy bands}},
  \href{http://dx.doi.org/10.1098/rspa.1963.0204}{\emph{Proc. Roy. Soc. Lond.
  A} {\bfseries 276} (1963) 238--257}.

\bibitem{Gutzwiller1963}
M.~C. Gutzwiller, \emph{{Effect of Correlation on the Ferromagnetism of
  Transition Metals}},
  \href{http://dx.doi.org/10.1103/PhysRevLett.10.159}{\emph{Phys. Rev. Lett.}
  {\bfseries 10} (1963) 159--162}.

\bibitem{Kanamori1963}
J.~Kanamori, \emph{{Electron Correlation and Ferromagnetism of Transition
  Metals}}, \href{http://dx.doi.org/10.1143/PTP.30.275}{\emph{Prog. Theor.
  Phys.} {\bfseries 30} (1963) 275--289}.

\bibitem{Tanizaki:2015rda}
Y.~Tanizaki, Y.~Hidaka and T.~Hayata, \emph{{Lefschetz-thimble analysis of the
  sign problem in one-site fermion model}},
  \href{http://dx.doi.org/10.1088/1367-2630/18/3/033002}{\emph{New J. Phys.}
  {\bfseries 18} (2016) 033002},
  [\href{https://arxiv.org/abs/1509.07146}{{\ttfamily 1509.07146}}].

\bibitem{Hayata:2015lzj}
T.~Hayata, Y.~Hidaka and Y.~Tanizaki, \emph{{Complex saddle points and the sign
  problem in complex Langevin simulation}},
  \href{http://dx.doi.org/10.1016/j.nuclphysb.2016.07.031}{\emph{Nucl. Phys. B}
  {\bfseries 911} (2016) 94--105},
  [\href{https://arxiv.org/abs/1511.02437}{{\ttfamily 1511.02437}}].

\bibitem{TanizakiLattice2016}
Y.~Tanizaki, Y.~Hidaka and T.~Hayata, \emph{{Lefschetz-thimble approach to the
  Silver Blaze problem of one-site fermion model}},
  \href{http://dx.doi.org/10.22323/1.256.0030}{\emph{PoS} {\bfseries
  LATTICE2016} (2016) 030}, [\href{https://arxiv.org/abs/1610.00393}{{\ttfamily
  1610.00393}}].

\bibitem{PasztorPesznyak2026}
A.~P{\'a}sztor and D.~Peszny{\'a}k, \emph{{Is it worth the effort to find
  Lefschetz thimbles? Integration contours with numerically optimal
  signal-to-noise ratios in simple fermionic toy models}},
  \href{http://dx.doi.org/10.1103/fywf-77b4}{\emph{Phys. Rev. D} {\bfseries
  113} (2026) 014506}, [\href{https://arxiv.org/abs/2509.07881}{{\ttfamily
  2509.07881}}].

\bibitem{Ferrenberg:1988yz}
A.~M. Ferrenberg and R.~H. Swendsen, \emph{{New Monte Carlo Technique for
  Studying Phase Transitions}},
  \href{http://dx.doi.org/10.1103/PhysRevLett.61.2635}{\emph{Phys. Rev. Lett.}
  {\bfseries 61} (1988) 2635--2638}.

\bibitem{Ferrenberg:1989ui}
A.~M. Ferrenberg and R.~H. Swendsen, \emph{{Optimized Monte Carlo analysis}},
  \href{http://dx.doi.org/10.1103/PhysRevLett.63.1195}{\emph{Phys. Rev. Lett.}
  {\bfseries 63} (1989) 1195--1198}.

\bibitem{Berges:2007nr}
J.~Berges and D.~Sexty, \emph{{Real-time gauge theory simulations from
  stochastic quantization with optimized updating}},
  \href{http://dx.doi.org/10.1016/j.nuclphysb.2008.01.018}{\emph{Nucl. Phys. B}
  {\bfseries 799} (2008) 306--329},
  [\href{https://arxiv.org/abs/0708.0779}{{\ttfamily 0708.0779}}].

\bibitem{Bloch:2017ods}
J.~Bloch, \emph{{Reweighting complex Langevin trajectories}},
  \href{http://dx.doi.org/10.1103/PhysRevD.95.054509}{\emph{Phys. Rev. D}
  {\bfseries 95} (2017) 054509},
  [\href{https://arxiv.org/abs/1701.00986}{{\ttfamily 1701.00986}}].

\bibitem{Bloch:2017sfg}
J.~Bloch, J.~Meisinger and S.~Schmalzbauer, \emph{{Reweighted complex Langevin
  and its application to two-dimensional QCD}},
  \href{http://dx.doi.org/10.22323/1.256.0046}{\emph{PoS} {\bfseries
  LATTICE2016} (2017) 046}, [\href{https://arxiv.org/abs/1701.01298}{{\ttfamily
  1701.01298}}].

\bibitem{BlochGlesaaen2018}
J.~Bloch, J.~Glesaaen, J.~J.~M. Verbaarschot and S.~Zafeiropoulos,
  \emph{{Complex Langevin Simulation of a Random Matrix Model at Nonzero
  Chemical Potential}},
  \href{http://dx.doi.org/10.1007/JHEP03(2018)015}{\emph{JHEP} {\bfseries 03}
  (2018) 015}, [\href{https://arxiv.org/abs/1712.07514}{{\ttfamily
  1712.07514}}].

\bibitem{Stratonovich1957}
R.~L. Stratonovich, \emph{{A method for the computation of quantum distribution
  functions}}, {\emph{Dokl. Akad. Nauk SSSR} {\bfseries 115} (1957)
  1097--1100}.

\bibitem{Hubbard:1959ub}
J.~Hubbard, \emph{{Calculation of partition functions}},
  \href{http://dx.doi.org/10.1103/PhysRevLett.3.77}{\emph{Phys. Rev. Lett.}
  {\bfseries 3} (1959) 77--78}.

\bibitem{Aarts:2009dg}
G.~Aarts, F.~A. James, E.~Seiler and I.-O. Stamatescu, \emph{{Adaptive stepsize
  and instabilities in complex Langevin dynamics}},
  \href{http://dx.doi.org/10.1016/j.physletb.2010.03.012}{\emph{Phys. Lett. B}
  {\bfseries 687} (2010) 154--159},
  [\href{https://arxiv.org/abs/0912.0617}{{\ttfamily 0912.0617}}].

\bibitem{AartsJamesLattice2010}
G.~Aarts and F.~A. James, \emph{{The XY model at finite chemical potential
  using complex Langevin dynamics}},
  \href{http://dx.doi.org/10.22323/1.105.0321}{\emph{PoS} {\bfseries
  LATTICE2010} (2010) 321}, [\href{https://arxiv.org/abs/1009.5838}{{\ttfamily
  1009.5838}}].

\bibitem{Aarts:2013uza}
G.~Aarts, P.~Giudice and E.~Seiler, \emph{{Localised distributions and criteria
  for correctness in complex Langevin dynamics}},
  \href{http://dx.doi.org/10.1016/j.aop.2013.06.019}{\emph{Annals Phys.}
  {\bfseries 337} (2013) 238--260},
  [\href{https://arxiv.org/abs/1306.3075}{{\ttfamily 1306.3075}}].

\bibitem{Barbour:1997ej}
I.~M. Barbour, S.~E. Morrison, E.~G. Klepfish, J.~B. Kogut and M.-P. Lombardo,
  \emph{{Results on finite density QCD}},
  \href{http://dx.doi.org/10.1016/S0920-5632(97)00484-2}{\emph{Nucl. Phys. B
  Proc. Suppl.} {\bfseries 60} (1998) 220--234},
  [\href{https://arxiv.org/abs/hep-lat/9705042}{{\ttfamily hep-lat/9705042}}].

\bibitem{Fodor:2001au}
Z.~Fodor and S.~D. Katz, \emph{{A New method to study lattice QCD at finite
  temperature and chemical potential}},
  \href{http://dx.doi.org/10.1016/S0370-2693(02)01583-6}{\emph{Phys. Lett. B}
  {\bfseries 534} (2002) 87--92},
  [\href{https://arxiv.org/abs/hep-lat/0104001}{{\ttfamily hep-lat/0104001}}].

\bibitem{Ejiri:2004yw}
S.~Ejiri, \emph{{Remarks on the multiparameter reweighting method for the study
  of lattice QCD at nonzero temperature and density}},
  \href{http://dx.doi.org/10.1103/PhysRevD.69.094506}{\emph{Phys. Rev. D}
  {\bfseries 69} (2004) 094506},
  [\href{https://arxiv.org/abs/hep-lat/0401012}{{\ttfamily hep-lat/0401012}}].

\bibitem{Hasenfratz2008}
A.~Hasenfratz, R.~Hoffmann and S.~Schaefer, \emph{{Reweighting towards the
  chiral limit}},
  \href{http://dx.doi.org/10.1103/PhysRevD.78.014515}{\emph{Phys. Rev. D}
  {\bfseries 78} (2008) 014515},
  [\href{https://arxiv.org/abs/0805.2369}{{\ttfamily 0805.2369}}].

\bibitem{Finkenrath:2012cz}
J.~Finkenrath, F.~Knechtli and B.~Leder, \emph{{Application of Domain
  Decomposition to the Evaluation of Fermion Determinant Ratios}},
  \href{http://dx.doi.org/10.22323/1.164.0190}{\emph{PoS} {\bfseries
  LATTICE2012} (2012) 190}, [\href{https://arxiv.org/abs/1211.1214}{{\ttfamily
  1211.1214}}].

\bibitem{Finkenrath2013}
J.~Finkenrath, F.~Knechtli and B.~Leder, \emph{{One flavor mass reweighting in
  lattice QCD}},
  \href{http://dx.doi.org/10.1016/j.nuclphysb.2013.10.019}{\emph{Nucl. Phys. B}
  {\bfseries 877} (2013) 441--456},
  [\href{https://arxiv.org/abs/1306.3962}{{\ttfamily 1306.3962}}].

\bibitem{Martino2017}
L.~Martino, V.~Elvira and F.~Louzada, \emph{{Effective sample size for
  importance sampling based on discrepancy measures}},
  \href{http://dx.doi.org/10.1016/j.sigpro.2016.08.025}{\emph{Signal
  Processing} {\bfseries 131} (2017) 386--401},
  [\href{https://arxiv.org/abs/1602.03572}{{\ttfamily 1602.03572}}].

\bibitem{Elvira2022}
V.~Elvira, L.~Martino and C.~P. Robert, \emph{{Rethinking the Effective Sample
  Size}}, \href{http://dx.doi.org/10.1111/insr.12500}{\emph{Int. Stat. Rev.}
  {\bfseries 90} (2022) 525--550},
  [\href{https://arxiv.org/abs/1809.04129}{{\ttfamily 1809.04129}}].

\bibitem{Fodor:2015doa}
Z.~Fodor, S.~D. Katz, D.~Sexty and C.~T{\"o}r{\"o}k, \emph{{Complex Langevin
  dynamics for dynamical QCD at nonzero chemical potential: A comparison with
  multiparameter reweighting}},
  \href{http://dx.doi.org/10.1103/PhysRevD.92.094516}{\emph{Phys. Rev. D}
  {\bfseries 92} (2015) 094516},
  [\href{https://arxiv.org/abs/1508.05260}{{\ttfamily 1508.05260}}].

\bibitem{RevuzYor1999}
D.~Revuz and M.~Yor, \emph{{Continuous Martingales and Brownian Motion}},
  vol.~293 of \emph{Grundlehren der mathematischen Wissenschaften}.
\newblock Springer, Berlin, Heidelberg, 3~ed., 1999,
  \href{http://dx.doi.org/10.1007/978-3-662-06400-9}{10.1007/978-3-662-06400-9}.

\bibitem{Efron:1979bxm}
B.~Efron, \emph{{Bootstrap Methods: Another Look at the Jackknife}},
  \href{http://dx.doi.org/10.1214/aos/1176344552}{\emph{Annals Statist.}
  {\bfseries 7} (1979) 1--26}.

\bibitem{FlyvbjergPetersen1989}
H.~Flyvbjerg and H.~G. Petersen, \emph{{Error estimates on averages of
  correlated data}}, \href{http://dx.doi.org/10.1063/1.457480}{\emph{J. Chem.
  Phys.} {\bfseries 91} (1989) 461--466}.

\bibitem{Wolff:2003sm}
{\scshape ALPHA} collaboration, U.~Wolff, \emph{{Monte Carlo errors with less
  errors}},
  \href{http://dx.doi.org/10.1016/S0010-4655(03)00467-3}{\emph{Comput. Phys.
  Commun.} {\bfseries 156} (2004) 143--153},
  [\href{https://arxiv.org/abs/hep-lat/0306017}{{\ttfamily hep-lat/0306017}}].

\bibitem{KloedenPlaten1992}
P.~E. Kloeden and E.~Platen, \emph{{Numerical Solution of Stochastic
  Differential Equations}}, vol.~23 of \emph{Applications of Mathematics}.
\newblock Springer, Berlin, Heidelberg, 1992,
  \href{http://dx.doi.org/10.1007/978-3-662-12616-5}{10.1007/978-3-662-12616-5}.

\end{thebibliography}\endgroup

\end{document}